\documentclass[conference]{IEEEtran}
\IEEEoverridecommandlockouts
\pdfoutput=1

\usepackage[T1]{fontenc}
\usepackage[utf8]{inputenc}
\usepackage{cite}
\usepackage{amsmath,amssymb}
\usepackage[scaled=0.83]{beramono}
\usepackage{booktabs}
\usepackage{tabularx}
\usepackage{array}
\usepackage{listings}
\usepackage{tikz}
\usetikzlibrary{arrows.meta,positioning,calc}
\usepackage{pgfplots}
\pgfplotsset{compat=1.18}
\usepackage[hyphens]{url}
\usepackage[hidelinks]{hyperref}
\usepackage{orcidlink}
\usepackage{microtype}

\definecolor{aonblue}{RGB}{28,69,135}
\definecolor{timrust}{RGB}{175,65,25}
\definecolor{upfteal}{RGB}{0,115,115}
\definecolor{hazred}{RGB}{175,30,30}

\let\origunderscore\_
\newcommand{\ubrk}{\origunderscore\allowbreak}
\DeclareRobustCommand{\code}[1]{\texorpdfstring{\ifmmode\texttt{#1}\else{\begingroup\let\_\ubrk\fontshape{n}\ttfamily #1\endgroup}\fi}{#1}}
\newcommand{\sectionproof}[2]{%
  \par\smallskip\noindent
  \begin{tikzpicture}[baseline]
    \node[anchor=north west, inner xsep=5pt, inner ysep=3pt,
          text width=\dimexpr\columnwidth-11pt\relax,
          fill=upfteal!5, draw=black!18, line width=0.35pt] (pb) {%
      {\sffamily\scriptsize\bfseries\color{upfteal}Section Proof (#1):} {\footnotesize #2}};
    \draw[draw=upfteal, line width=1.6pt] (pb.north west) -- (pb.south west);
  \end{tikzpicture}\par\smallskip
}

\newcommand{\SVLANGCOMMIT}{4b84cee6}
\newcommand{\SVPPCOMMIT}{8e02997}
\newcommand{\SVPPDELCOMMIT}{02ce30b}
\newcommand{\INFCOMMIT}{9be07d3}
\newcommand{\ARCHINFO}{arm64 macOS, Apple Clang 21.0}

\newcommand{\SDKCORELOC}{8,070}
\newcommand{\SDKFELOC}{23,237}
\newcommand{\SDKIRLOC}{9,083}
\newcommand{\SDKABILOC}{1,918}
\newcommand{\SDKBINDLOC}{8,302}
\newcommand{\SDKTOOLSLOC}{23,282}
\newcommand{\SDKSRCLOC}{73,892}
\newcommand{\SDKTESTLOC}{7,751}
\newcommand{\SDKTOTALLOC}{81,643}

\newcommand{\SVLANGRUSTLOC}{158,614}
\newcommand{\SVPPLOC}{88,254}
\newcommand{\SVPPDELLOC}{16,351}
\newcommand{\INFLOC}{159,225}
\newcommand{\INFCRATES}{29}
\newcommand{\INFUPFLOC}{19,455}
\newcommand{\INFSVLLOC}{12,076}
\newcommand{\INFMCPLOC}{10,941}
\newcommand{\INFDUPTOTAL}{42,472}

\newcommand{\CABISYMBOLS}{39}
\newcommand{\LINTRULES}{436}
\newcommand{\SDKCTESTS}{14}
\newcommand{\PYTESTS}{9}
\newcommand{\RUSTTESTS}{11}
\newcommand{\TSTESTS}{7}
\newcommand{\SVPPCTESTS}{272}

\newcommand{\CSMOKELOC}{141}
\newcommand{\CPLUGINLOC}{123}
\newcommand{\PYAUDITLOC}{68}
\newcommand{\DRIFTAUDITLOC}{81}
\newcommand{\SMALLTOOLMAXLOC}{150}

\newcommand{\PROOFONEENT}{28}
\newcommand{\PROOFONENETS}{1}
\newcommand{\PROOFONEVARS}{2}
\newcommand{\PROOFONESC}{2}
\newcommand{\PROOFONERDL}{5}
\newcommand{\PROOFONESHADOW}{3}
\newcommand{\EPOCHLIVEEND}{1}

\newcommand{\COLDQUERYUS}{615\,$\mu$s}
\newcommand{\EARLYCUTOFFUS}{10\,$\mu$s}
\newcommand{\PORTEDITUS}{609\,$\mu$s}
\newcommand{\CUTOFFSPEEDUP}{62.7$\times$}
\newcommand{\EPOCHITERS}{1,000}
\newcommand{\EPOCHRSSMB}{4.1\,MiB}
\newcommand{\MONORSSMB}{60.2\,MiB}

\newcommand{\ARROWMAXENT}{53,005}
\newcommand{\ARROWMAXMS}{0.9\,ms}
\newcommand{\JSONMAXMS}{33.5\,ms}
\newcommand{\CARROWMAXMS}{0.7\,ms}
\newcommand{\CJSONMAXMS}{7.1\,ms}
\newcommand{\JSONMAXMB}{6.2\,MiB}
\newcommand{\ARROWSPEEDUP}{37.3$\times$}
\newcommand{\CARROWSPEEDUP}{9.6$\times$}

\begin{document}

\title{svlang-sdk: A Zero-Dependency Multi-Domain Compiler SDK for Modular VLSI Frontend Verification and EDA}

\author{\IEEEauthorblockN{Mayur Kubavat\textsuperscript{*}, Milan Kubavat\textsuperscript{\dag}, and Yash Kubavat\textsuperscript{\dag}}%
\thanks{\textsuperscript{*}Independent research (Mountain View, CA, USA). Corresponding author (ORCID: \href{https://orcid.org/0009-0009-1087-8558}{0009-0009-1087-8558}). Views and code are the authors' own and do not represent their employers.}%
\thanks{\textsuperscript{\dag}Independent research (Bengaluru, KA, India).}}

\maketitle
\thispagestyle{plain}

\begin{abstract}
VLSI frontend flows parse the same chip five times. A linter reads SystemVerilog, a low-power checker reads UPF, a timing checker reads SDC, a register generator reads SystemRDL or IP-XACT, and a virtual prototype reads SystemC. Each tool builds its own elaboration graph, caches its own stale state, and hides its internals behind a C++ ABI or a text dump. Custom teams then write brittle scripts to glue them together, while interactive IDEs and AI agents stall on full-chip re-elaboration and megabyte JSON payloads.

We present \code{svlang-sdk}, a \SDKSRCLOC{}-line zero-dependency C++23 (\code{-fno-exceptions -fno-rtti}) hardware compiler spine and frozen C11 SDK (\code{libsvlang\_sdk\_c}). Five acyclic layers separate concerns without third-party runtime dependencies: (0)~a Salsa-style incremental query host (\code{AnalysisHost}/\code{AnalysisSnapshot}) with durability tiers, early cutoff, cooperative cancellation, and epoch-scoped arenas; (1)~five pluggable frontends (SystemVerilog, UPF~3.1, SystemC~3.0, SDC, and SystemRDL/IP-XACT) bound onto one dense \code{EntityId} graph with non-destructive OpenUSD-style overlays and \code{ExplainValueSource} provenance; (2)~a word-level SSA RTL netlist, immutable \code{.svdb} snapshots, Hydra-style merging views, and macro-aware transactional \code{AtomicChange} refactoring; (3)~a dual-plane polyglot boundary pairing \CABISYMBOLS{} exported C11 symbols (zero leaked C++ \code{\_Z*} symbols) with the header-only Apache Arrow C Data Interface and bindings in C++23, Python, Rust, and TypeScript; and (4)~uniform LSP~3.17, native MCP~2026-07-28, DAP~v1.71, and Surfer WCP servers.

Across our live toolchain, linking \code{svlang-sdk} deleted \SVPPDELLOC{} lines of duplicated frontend code from our \SVPPLOC{}-line \code{sv++} simulator, drives \LINTRULES{} static lint rules in \code{svlang-lint}, and exposes the exact \INFDUPTOTAL{}-line consolidation seam in our \INFLOC{}-line Rust formal verifier \code{InFormal}. On Apple Silicon (\ARCHINFO{}), all \SDKCTESTS{} C++23 test suites pass under Debug, ASan+UBSan, TSan, and Release; comment-only edits trigger early cutoff in \EARLYCUTOFFUS{} while holding steady RSS across \EPOCHITERS{} edit epochs; zero-copy Arrow exports \ARROWMAXENT{} entities in \ARROWMAXMS{} (\ARROWSPEEDUP{} faster than JSON); and four polyglot small-tool proofs each fit in under \SMALLTOOLMAXLOC{} lines.
\end{abstract}


\section{Introduction}
\label{sec:intro}

A modern system-on-chip frontend never fits inside one file or one language. RTL logic lives in IEEE~1800-2023 SystemVerilog~\cite{ieee1800_2023} alongside UVM verification environments~\cite{ieee1800_2_2020}, while power domains and isolation rules sit in IEEE~1801 UPF~\cite{ieee1801_2024}, timing exceptions sit in Synopsys SDC, register maps sit in Accellera SystemRDL~2.0~\cite{accellera_rdl_2018} or IEEE~1685 IP-XACT~\cite{ieee1685_2022}, and virtual prototypes sit in IEEE~1666-2023 SystemC~\cite{ieee1666_2023}.

In practice, teams run five separate frontends to read those five files. Each linter, simulator, formal prover, and IDE builds its own parser, its own symbol table, and its own private data model. When a signal moves from one power domain to another, or when a register field changes reset polarity, the five tools disagree silently. Engineers then write fragile scripts around text logs and JSON dumps to reconcile what the compilers already knew.

Existing open-source compiler platforms solve only parts of this stack. Slang~\cite{popoloski2024slang} parses and elaborates SystemVerilog accurately, yet leaves UPF, SDC, RDL, SystemC, incremental editor invalidation, and polyglot FFI to downstream callers. Surelog and UHDM~\cite{dargelas2020surelog} serialize SystemVerilog trees through a VPI-shaped object graph that slows internal compiler passes. Yosys~\cite{wolf2013yosys} centers synthesis on an unconstrained mutable netlist (\code{RTLIL}) without formal pass-preservation contracts. MLIR and CIRCT~\cite{lattner2021mlir,eldridge2021circt} offer modular multi-level dialects, but long-lived IDE and agent daemons pay a heavy price for large transitive link graphs and immortal \code{MLIRContext} uniquing arenas that retain superseded AST and IR nodes across edits.

This paper presents \code{svlang-sdk}, a \SDKSRCLOC{}-line zero-dependency C++23 (\code{-fno-exceptions -fno-rtti}) hardware compiler spine and frozen C11 SDK (\code{libsvlang\_sdk\_c}) designed to anchor both large EDA engines and sub-150-line frontend scripts on one shared design graph. Rather than rewriting every tool in one language or lowering everything through a heavy generic compiler framework, \code{svlang-sdk} combines four systems ideas borrowed from compilers, scene graphs, and columnar data engines:
\begin{enumerate}
  \item \textbf{Epoch-scoped incremental queries (Layer~0):} A Salsa-style~\cite{salsa_rs} \code{AnalysisHost}/\code{AnalysisSnapshot} engine tracks three file durability tiers, cuts off downstream recomputation when interface hashes stay stable, cancels stale readers deterministically via \code{Result<T>}, and reclaims superseded AST/IR memory in $O(1)$ via reference-counted \code{EpochArena}s.
  \item \textbf{Non-destructive multi-domain overlays (Layers~1--2):} Five pluggable frontends (SystemVerilog, UPF~3.1, SystemC~3.0, SDC, and SystemRDL/IP-XACT) attach onto one dense \code{EntityId} graph (\code{DesignGraph}) that keeps \code{kNet} and \code{kVar} distinct, layers external intent via OpenUSD-style~\cite{pixar_openusd} applied overlays with \code{ExplainValueSource} provenance, and guards multi-file edits with macro-aware \code{AtomicChange} transactions.
  \item \textbf{A dual-plane polyglot firewall (Layer~3):} \code{libsvlang\_sdk\_c} restricts the ABI boundary to \CABISYMBOLS{} opaque-handle C11 functions (zero leaked C++ \code{\_Z*} symbols) plus a 6-SPI C plugin table, while bulk graph tables cross zero-copy via the header-only Apache Arrow C Data Interface~\cite{apache_arrow_c_abi} into Python, Rust, and TypeScript.
  \item \textbf{Uniform IDE, debug, and agent projections (Layer~4):} LSP~3.17~\cite{microsoft2024lsp}, native MCP~2026-07-28~\cite{mcp_spec_2026} (with snapshot-enforced read-only isolation, byte budgets, and durable \code{TaskStore}), DAP~v1.71~\cite{microsoft2024dap}, and Surfer WCP~\cite{surfer_wcp} sit as thin adapters above the same snapshot host.
\end{enumerate}

The paper follows one running multi-domain design (\code{soc\_pmu\_timer}) from a single keystroke to an Arrow table and a formal witness bundle. Each section builds one mental chunk, links directly to the problem solved by the next section, and ends with an explicit proof contract backed by our live repositories (\code{svlang}~\code{\SVLANGCOMMIT{}}, \code{sv++}~\code{\SVPPCOMMIT{}}, and \code{InFormal}~\code{\INFCOMMIT{}}) and reproducible scripts.

\sectionproof{I -- Codebase Footprint \& Zero-Dependency Audit}{%
On clean commit \code{\SVLANGCOMMIT{}}, \code{svlang-sdk} spans \SDKSRCLOC{} non-test LOC plus \SDKTESTLOC{} test LOC (\SDKTOTALLOC{} total) across five strictly acyclic C++23 layers verified by Stage~[1/7] of \code{sdk/scripts/gate.sh} with zero third-party runtime libraries. Linking this spine deleted \SVPPDELLOC{} lines of duplicated frontend code from \code{sv++} (commit \code{\SVPPDELCOMMIT{}}) and isolates \INFDUPTOTAL{} lines of parallel UPF, structural-graph, and MCP code in \code{InFormal} (\code{\INFCOMMIT{}}).}

\section{Running Example and Architectural Trade-Offs}
\label{sec:overview}

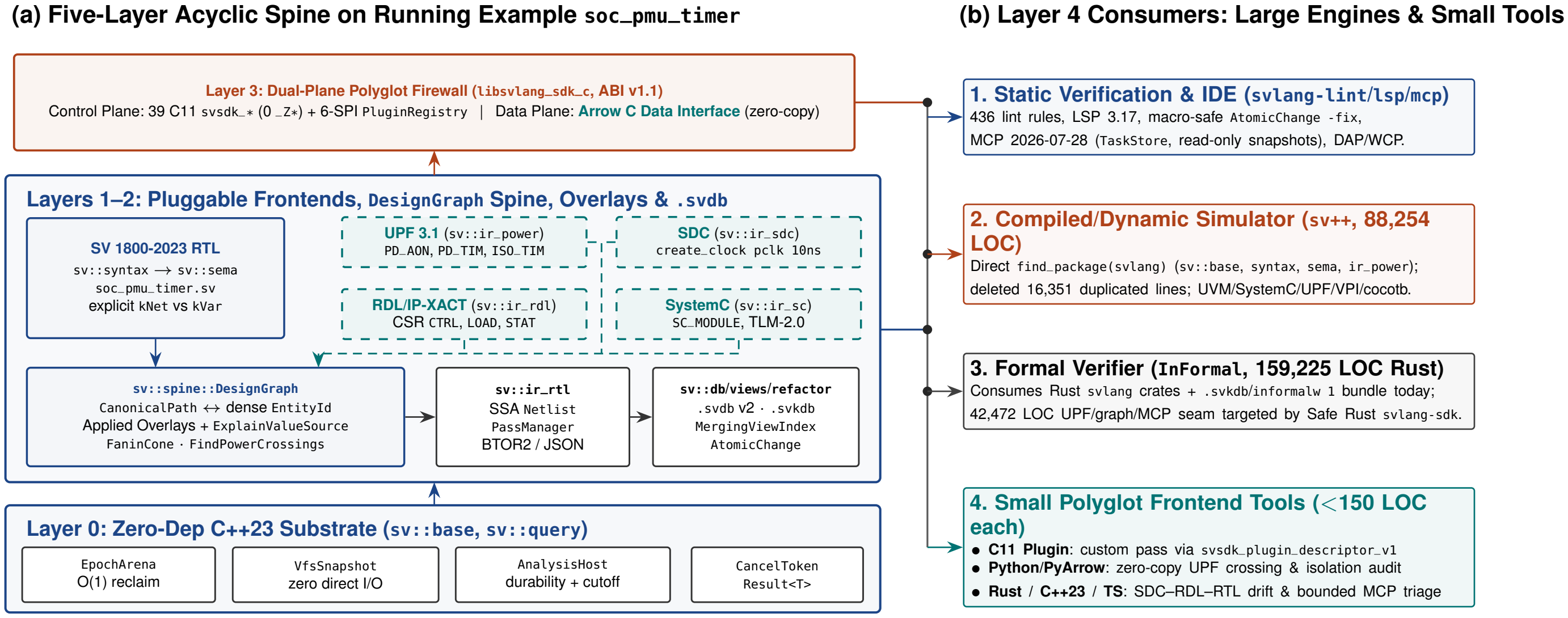
\begin{figure*}[t]
\centering
\begin{tikzpicture}[
  x=1mm, y=1mm,
  font=\sffamily\scriptsize,
  >=Stealth,
  modbox/.style={draw=black!80, line width=0.55pt, fill=white, rounded corners=1pt},
  spinebox/.style={draw=aonblue, line width=0.65pt, fill=aonblue!5, rounded corners=1.2pt, align=center},
  ovbox/.style={draw=upfteal, dashed, line width=0.65pt, fill=upfteal!7, rounded corners=1pt, align=center},
  abibox/.style={draw=timrust, line width=0.7pt, fill=timrust!6, rounded corners=1.2pt, align=center},
  toolcard/.style={draw=black!80, line width=0.5pt, fill=black!3, rounded corners=1pt, align=left},
  sig/.style={->, draw=black!80, line width=0.5pt},
  ovsig/.style={->, draw=upfteal, densely dashed, line width=0.55pt},
  dot/.style={circle, fill=black!85, inner sep=0pt, minimum size=1.1mm}
]

  \node[anchor=west, font=\sffamily\footnotesize\bfseries] at (0.5,73.5) {(a) Five-Layer Acyclic Spine on Running Example \code{soc\_pmu\_timer}};

  \draw[draw=aonblue, line width=0.75pt, fill=aonblue!4, rounded corners=1.5pt] (1.0,4.0) rectangle (103.0,16.5);
  \node[anchor=north west, text=aonblue, font=\sffamily\scriptsize\bfseries] at (2.2,16.0) {Layer 0: Zero-Dep C++23 Substrate (\code{sv::base}, \code{sv::query})};
  \node[modbox, minimum width=22.5mm, minimum height=6.4mm, font=\sffamily\tiny, align=center] (l0a) at (14.2,8.4) {\code{EpochArena}\\O(1) reclaim};
  \node[modbox, minimum width=24.0mm, minimum height=6.4mm, font=\sffamily\tiny, align=center] (l0b) at (39.5,8.4) {\code{VfsSnapshot}\\zero direct I/O};
  \node[modbox, minimum width=25.0mm, minimum height=6.4mm, font=\sffamily\tiny, align=center] (l0c) at (66.0,8.4) {\code{AnalysisHost}\\durability + cutoff};
  \node[modbox, minimum width=20.0mm, minimum height=6.4mm, font=\sffamily\tiny, align=center] (l0d) at (91.0,8.4) {\code{CancelToken}\\\code{Result<T>}};

  \draw[draw=aonblue, line width=0.75pt, fill=aonblue!3, rounded corners=1.5pt] (1.0,19.2) rectangle (103.0,55.0);
  \node[anchor=north west, text=aonblue, font=\sffamily\scriptsize\bfseries] at (2.2,54.4) {Layers 1--2: Pluggable Frontends, \code{DesignGraph} Spine, Overlays \& \code{.svdb}};

  \node[spinebox, minimum width=30.0mm, minimum height=14.0mm, font=\sffamily\tiny] (svfe) at (18.5,43.0) {
    {\bfseries\color{aonblue}SV 1800-2023 RTL}\\[1pt]
    \code{sv::syntax} $\to$ \code{sv::sema}\\
    \code{soc\_pmu\_timer.sv}\\
    explicit \code{kNet} vs \code{kVar}
  };

  \node[ovbox, minimum width=28.5mm, minimum height=5.8mm, font=\sffamily\tiny] (ovupf) at (54.5,47.2) {{\bfseries\color{upfteal}UPF 3.1} (\code{sv::ir\_power})\\[-0.5pt]\code{PD\_AON}, \code{PD\_TIM}, \code{ISO\_TIM}};
  \node[ovbox, minimum width=28.5mm, minimum height=5.8mm, font=\sffamily\tiny] (ovsdc) at (86.5,47.2) {{\bfseries\color{upfteal}SDC} (\code{sv::ir\_sdc})\\[-0.5pt]\code{create\_clock pclk 10ns}};
  \node[ovbox, minimum width=28.5mm, minimum height=5.8mm, font=\sffamily\tiny] (ovrdl) at (54.5,38.8) {{\bfseries\color{upfteal}RDL/IP-XACT} (\code{sv::ir\_rdl})\\[-0.5pt]CSR \code{CTRL}, \code{LOAD}, \code{STAT}};
  \node[ovbox, minimum width=28.5mm, minimum height=5.8mm, font=\sffamily\tiny] (ovsc)  at (86.5,38.8) {{\bfseries\color{upfteal}SystemC} (\code{sv::ir\_sc})\\[-0.5pt]\code{SC\_MODULE}, TLM-2.0};

  \node[spinebox, minimum width=44.0mm, minimum height=11.5mm, font=\sffamily\tiny] (dg) at (25.5,26.8) {
    {\bfseries\color{aonblue}\code{sv::spine::DesignGraph}}\\[0.5pt]
    \code{CanonicalPath} $\leftrightarrow$ dense \code{EntityId}\\
    Applied Overlays + \code{ExplainValueSource}\\
    \code{FaninCone} $\cdot$ \code{FindPowerCrossings}
  };

  \node[modbox, minimum width=22.5mm, minimum height=11.5mm, font=\sffamily\tiny, align=center] (rtlir) at (62.5,26.8) {
    {\bfseries\code{sv::ir\_rtl}}\\[0.5pt]
    SSA \code{Netlist}\\
    \code{PassManager}\\
    BTOR2 / JSON
  };

  \node[modbox, minimum width=24.0mm, minimum height=11.5mm, font=\sffamily\tiny, align=center] (svdb) at (88.5,26.8) {
    {\bfseries\code{sv::db}/\code{views}/\code{refactor}}\\[0.5pt]
    \code{.svdb} v2 $\cdot$ \code{.svkdb}\\
    \code{MergingViewIndex}\\
    \code{AtomicChange}
  };

  \draw[sig, draw=aonblue] (svfe.south) -- (18.5,32.55);
  \draw[draw=upfteal, densely dashed, line width=0.55pt] (ovupf.east) -- (70.5,47.2) -- (70.5,34.2);
  \draw[draw=upfteal, densely dashed, line width=0.55pt] (ovsdc.west) -- (70.5,47.2);
  \draw[draw=upfteal, densely dashed, line width=0.55pt] (ovrdl.south) -- (54.5,34.2);
  \draw[draw=upfteal, densely dashed, line width=0.55pt] (ovsc.south) -- (86.5,34.2);
  \draw[draw=upfteal, densely dashed, line width=0.55pt] (86.5,34.2) -- (37.5,34.2);
  \draw[ovsig] (37.5,34.2) -- (37.5,32.55);
  \draw[sig] (dg.east) -- (rtlir.west);
  \draw[sig] (rtlir.east) -- (svdb.west);

  \node[abibox, minimum width=98.0mm, minimum height=11.2mm, font=\sffamily\tiny] (l3) at (51.0,63.5) {
    {\bfseries\color{timrust}Layer 3: Dual-Plane Polyglot Firewall (\code{libsvlang\_sdk\_c}, ABI v1.1)}\\[0.8pt]
    Control Plane: \CABISYMBOLS{} C11 \code{svsdk\_*} (0 \code{\_Z*}) + 6-SPI \code{PluginRegistry} $\;\vert\;$
    Data Plane: {\bfseries\color{upfteal}Arrow C Data Interface} (zero-copy)
  };

  \draw[sig, draw=aonblue] (51.0,16.5) -- (51.0,19.2);
  \draw[sig, draw=timrust] (51.0,55.0) -- (51.0,57.9);

  \node[anchor=west, font=\sffamily\footnotesize\bfseries] at (111.0,73.5) {(b) Layer 4 Consumers: Large Engines \& Small Tools};

  \node[toolcard, draw=aonblue, fill=aonblue!4, text width=58.0mm, inner sep=2.2pt] (t1) at (142.5,61.8) {
    {\bfseries\color{aonblue}1. Static Verification \& IDE (\code{svlang-lint}/\code{lsp}/\code{mcp})}\\[0.8pt]
    {\tiny \LINTRULES{} lint rules, LSP~3.17, macro-safe \code{AtomicChange} \code{--fix},\\[-0.3pt]
    MCP~2026-07-28 (\code{TaskStore}, read-only snapshots), DAP/WCP.}
  };

  \node[toolcard, draw=timrust, fill=timrust!4, text width=58.0mm, inner sep=2.2pt] (t2) at (142.5,45.8) {
    {\bfseries\color{timrust}2. Compiled/Dynamic Simulator (\code{sv++}, \SVPPLOC{} LOC)}\\[0.8pt]
    {\tiny Direct \code{find\_package(svlang)} (\code{sv::base}, \code{syntax}, \code{sema}, \code{ir\_power});\\[-0.3pt]
    deleted \SVPPDELLOC{} duplicated lines; UVM/SystemC/UPF/VPI/cocotb.}
  };

  \node[toolcard, draw=black!75, fill=black!3, text width=58.0mm, inner sep=2.2pt] (t3) at (142.5,29.8) {
    {\bfseries 3. Formal Verifier (\code{InFormal}, \INFLOC{} LOC Rust)}\\[0.8pt]
    {\tiny Consumes Rust \code{svlang} crates + \code{.svkdb}/\code{informalw 1} bundle today;\\[-0.3pt]
    \INFDUPTOTAL{} LOC UPF/graph/MCP seam targeted by Safe Rust \code{svlang-sdk}.}
  };

  \node[toolcard, draw=upfteal, fill=upfteal!6, text width=58.0mm, inner sep=2.2pt] (t4) at (142.5,11.6) {
    {\bfseries\color{upfteal}4. Small Polyglot Frontend Tools ($<$\SMALLTOOLMAXLOC{} LOC each)}\\[0.8pt]
    {\tiny $\bullet$ \textbf{C11 Plugin}: custom pass via \code{svsdk\_plugin\_descriptor\_v1}\\
     $\bullet$ \textbf{Python/PyArrow}: zero-copy UPF crossing \& isolation audit\\
     $\bullet$ \textbf{Rust / C++23 / TS}: SDC--RDL--RTL drift \& bounded MCP triage}
  };

  \draw[draw=timrust, line width=0.6pt] (100.0,63.5) -- (108.5,63.5);
  \draw[draw=aonblue, line width=0.6pt] (103.0,37.0) -- (108.5,37.0);
  \draw[draw=black!65, line width=0.6pt] (108.5,11.6) -- (108.5,63.5);
  \node[dot] at (108.5,63.5) {};
  \node[dot] at (108.5,45.8) {};
  \node[dot] at (108.5,37.0) {};
  \node[dot] at (108.5,29.8) {};
  \draw[sig, draw=aonblue] (108.5,61.8) -- (t1.west);
  \draw[sig, draw=timrust] (108.5,45.8) -- (t2.west);
  \draw[sig, draw=black!75] (108.5,29.8) -- (t3.west);
  \draw[sig, draw=upfteal] (108.5,11.6) -- (t4.west);

\end{tikzpicture}
\caption{Architecture of \code{svlang-sdk}. (a)~Five acyclic, zero-dependency C++23 layers separate incremental query state and epoch arenas (Layer~0), pluggable multi-domain frontends and non-destructive overlays on dense \code{EntityId}s (Layers~1--2), and a frozen v1.1 C11/Arrow dual-plane ABI (Layer~3). (b)~One spine feeds both large production engines (\code{svlang-lint}/\code{lsp}, \code{sv++}, \code{InFormal}) and compact polyglot frontend checkers in C11, Python, Rust, and TypeScript.}
\label{fig:arch}
\end{figure*}

To keep five compiler layers concrete, every mechanism in this paper operates on one small multi-domain subsystem: \code{soc\_pmu\_timer} (Fig.~\ref{fig:arch}a). The design contains two SystemVerilog modules (\code{u\_timer} and \code{soc\_pmu\_timer}), an IEEE~1801 UPF script partitioning \code{PD\_AON} and \code{PD\_TIM}, an SDC file defining \code{pclk} and I/O delays, a SystemRDL~2.0 register map (\code{CTRL} at \code{0x00}, \code{LOAD} at \code{0x04}), and a SystemC/TLM-2.0 wrapper (\code{soc\_pmu\_timer\_sc}). Figure~\ref{fig:motivating_code} shows the compact multi-domain excerpt executed directly by our proof binary.

\begin{figure}[t]
\centering
\begin{lstlisting}[language=Verilog]
// (a) rtl/soc_pmu_timer.sv (active kLow RTL)
`define IRQ_EN(a, b) ((a) & (b))
module u_timer(input logic pclk, por_n,
  input logic [15:0] load_q, output logic tim_irq);
  logic [15:0] count_q;  logic cfg_en;
  always_ff @(posedge pclk or negedge por_n)
    if (!por_n) count_q <= 16'd0; else count_q <= load_q;
  assign tim_irq = `IRQ_EN(cfg_en, (count_q == 16'd1));
endmodule
module soc_pmu_timer(input logic pclk, por_n,
  input logic [15:0] load_q, output logic irq_out);
  wire tim_irq_net;
  u_timer u_tim(.pclk, .por_n, .load_q, .tim_irq(tim_irq_net));
  assign irq_out = tim_irq_net;
endmodule
\end{lstlisting}
\vspace{1.5pt}
\begin{lstlisting}
// (b) External domain overlays (zero edits to RTL)
UPF: create_power_domain PD_TIM -elements {u_tim}
SDC: create_clock -name pclk -period 10.0 [get_ports pclk]
RDL: reg { field { sw=rw; hw=r; } val[15:0]=16'h0024; } LOAD @ 0x04;
SC:  SC_MODULE(soc_pmu_timer_sc) { simple_target_socket<...,32> apb; };
\end{lstlisting}
\vspace{-4pt}
\caption{Running five-format example \code{soc\_pmu\_timer}. Unmodified SystemVerilog RTL (a) carries a preprocessor macro (\code{\textasciigrave IRQ\_EN}) and explicit \code{wire}/\code{logic} declarations; four external files (b) attach power, timing, register, and ESL metadata without touching the RTL source.}
\label{fig:motivating_code}
\end{figure}

Walking one realistic engineering workflow across Fig.~\ref{fig:motivating_code} exposes four failure modes that recur across VLSI frontend flows:
\begin{enumerate}
  \item \textbf{Edit-storm re-elaboration and memory creep.} An engineer edits a comment inside \code{u\_timer}. A batch frontend re-parses the entire UVM library and parent SoC; an immortal compiler context retains every previous AST generation in RAM.
  \item \textbf{Silent cross-domain override drift.} An IP UPF script places \code{tim\_irq\_net} in \code{PD\_TIM}, an SoC UPF script moves it to \code{PD\_TIM\_ISO}, and a sleep-mode experiment overrides it to \code{PD\_OFF}. If the tool mutates an in-place \code{domain} string on the net struct, the engineer cannot ask which layer won or which layers were shadowed.
  \item \textbf{Macro-corrupting automated fixes.} A static linter or AI agent proposes a text patch inside \code{assign tim\_irq = \textasciigrave IRQ\_EN(...)}. Naive byte-range replacement erases the macro invocation or leaves broken syntax on disk before any check runs.
  \item \textbf{ABI lock-in and JSON stalls.} A verification engineer wants a 70-line Python script to query all power crossings with Polars or PyArrow, or an MCP agent asks for a cone slice. Linking C++ STL headers across compilers fails ABI checks; serializing 50,000 entities into JSON burns tens of milliseconds and blows agent context limits.
\end{enumerate}

\begin{table*}[t]
\centering
\caption{Design Trade-Offs Against Reference Compiler and EDA Platforms}
\label{tab:arch_compare}
\scriptsize
\setlength{\tabcolsep}{4.0pt}
\begin{tabularx}{\textwidth}{@{}p{2.6cm} >{\raggedright\arraybackslash}X >{\raggedright\arraybackslash}X >{\raggedright\arraybackslash}X@{}}
\toprule
Platform & Primary Strength & Avoided Pattern & Adopted in \code{svlang-sdk} \\
\midrule
MLIR / CIRCT~\cite{lattner2021mlir,eldridge2021circt} & Multi-level dialects, IR verifiers & Immortal \code{MLIRContext}, heavy link graph, \code{!hw.inout} & Explicit \code{VerifyTopologyPass}, strict layer separation \\
Slang~\cite{popoloski2024slang} & Accurate SV 1800 frontend & Single-domain C++ API without overlays or C ABI & Staged SV parse/elab + multi-domain spine \\
Surelog / UHDM~\cite{dargelas2020surelog} & Standardized SV data model & VPI-shaped dynamic traversal for inner passes & Dense \code{EntityId} SoA tables; VPI only as adapter \\
Yosys~\cite{wolf2013yosys} & Fast RTLIL synthesis passes & Mutable god-IR without preservation contracts & Typed \code{PassManager} + \code{PreservedAnalyses} \\
Roslyn / Salsa~\cite{roslyn_redgreen,salsa_rs} & Lossless CST, incremental queries & Per-file stub indexing (breaks SV \code{\textasciigrave include}/\code{generate}) & \code{AnalysisHost}/\code{Snapshot}, durability, early cutoff \\
OpenUSD~\cite{pixar_openusd} & Layered non-destructive opinions & Silent overrides without audit trails & Precedence stack + \code{ExplainValueSource} \\
\bottomrule
\end{tabularx}
\end{table*}

Table~\ref{tab:arch_compare} summarizes why \code{svlang-sdk} picks a narrow C++23 microkernel instead of rebasing onto MLIR or wrapping an existing single-domain parser. Keeping core libraries strictly free of third-party dependencies, C++ exceptions, RTTI, and direct filesystem I/O makes every higher layer predictable: memory frees on epoch drop, cancellation propagates through \code{sv::Result<T>}, and one frozen C11 library serves every host language. To see how the first failure mode disappears, we start at Layer~0 and trace a single keystroke.

\sectionproof{II -- Five-Format Unification on \code{soc\_pmu\_timer}}{%
\code{bench/sdk\_paper\_bench.cpp} (\code{RunFiveFormatProof}) parses all five excerpts of Fig.~\ref{fig:motivating_code} into one \code{DesignGraph} containing \PROOFONEENT{} entities (\PROOFONENETS{} \code{kNet}, \PROOFONEVARS{} \code{kVar}, \PROOFONESC{} SystemC objects, \PROOFONERDL{} RDL register/field nodes), resolves \PROOFONESHADOW{} shadowed UPF opinions via \code{ExplainValueSource}, flags the unisolated \code{PD\_OFF}\,$\to$\,\code{PD\_AON} crossing, and rejects a macro-dropping edit with \code{drops\_macro\_call}.}

\section{Layer 0: Incremental Query Host and Epoch Memory}
\label{sec:layer0}

Why does editing one comment line inside \code{u\_timer.sv} force a batch compiler to re-elaborate an entire SoC, and why do long-lived compiler daemons leak RAM? Both failures stem from the same cause: conflating mutable input state with derived analysis state inside one long-lived heap.

Layer~0 (\code{sv::base} and \code{sv::query}, \SDKCORELOC{} LOC including spine/refactor/plugin core) separates those roles cleanly into four primitives:
\begin{itemize}
  \item \textbf{Pure \code{VfsOverlay} / \code{VfsSnapshot}:} Layer~0 libraries perform zero direct filesystem I/O. An outer host ingests source buffers into an immutable \code{VfsSnapshot} tagged with content hashes and one of three durability tiers: \code{kHigh} (UVM libraries, vendor IP), \code{kMedium} (shared packages, interfaces), and \code{kLow} (actively edited RTL, UPF, or SDC).
  \item \textbf{Salsa-style \code{AnalysisHost} / \code{AnalysisSnapshot}:} \code{AnalysisHost} holds the mutable VFS, a monotonic \code{Revision}, per-tier durability watermarks, and the memo table (\code{MemoEntry} storing \code{input\_hash}, \code{semantic\_hash}, \code{verified\_at}, and \code{changed\_at}). Readers acquire a cheap immutable \code{AnalysisSnapshot} pinned to one revision.
  \item \textbf{Cooperative \code{CancellationToken} without exceptions:} Every query and compiler pass checks \code{SV\_TRY(snap.CheckCancelled(...))}. Because the SDK builds with \code{-fno-exceptions -fno-rtti}, cancellation unwinds deterministically via \code{std::expected} (\code{ErrorCode::kCancelled}) and crosses the C11 ABI without stack-unwinding UB.
  \item \textbf{Reference-counted \code{EpochArena}:} Every revision rotates to a fresh bump-pointer \code{EpochArena} held by \code{std::shared\_ptr<State>}. Readers pinned to revision $R_k$ keep Epoch~$k$ alive; the instant the last reader drops \code{snap}$_k$, the entire epoch frees in $O(1)$.
\end{itemize}

\begin{figure*}[t]
\centering
\begin{tikzpicture}[
  x=1mm, y=1mm,
  font=\sffamily\scriptsize,
  >=Stealth,
  lane/.style={line width=0.55pt, draw=black!75, fill=white, rounded corners=0.8pt},
  tealbar/.style={line width=0.6pt, draw=upfteal, fill=upfteal!9, rounded corners=0.8pt},
  rustbar/.style={line width=0.6pt, draw=timrust, fill=timrust!9, rounded corners=0.8pt},
  bluebar/.style={line width=0.6pt, draw=aonblue, fill=aonblue!7, rounded corners=0.8pt},
  redbar/.style={line width=0.6pt, draw=hazred, fill=hazred!8, rounded corners=0.8pt}
]

  \foreach \xx/\lbl in {32/R_0\;(\text{Cold Load}), 84/R_1\;(\text{Comment Edit on }\code{kLow}), 136/R_2\;(\text{Port Edit on }\code{kLow})} {
    \draw[densely dotted, draw=black!35, line width=0.45pt] (\xx,19.5) -- (\xx,62.0);
    \node[anchor=south, font=\sffamily\tiny\bfseries, text=black!80] at (\xx+20,62.3) {$\lbl$};
  }
  \draw[densely dotted, draw=black!35, line width=0.45pt] (175,19.5) -- (175,62.0);

  \fill[upfteal!5] (84,19.5) rectangle (136,61.5);
  \fill[timrust!5] (136,19.5) rectangle (175,61.5);

  \node[anchor=east, font=\sffamily\scriptsize\bfseries, text=aonblue] at (30,56.5) {\code{kHigh} (UVM/IP)};
  \draw[bluebar] (32,53.5) rectangle (84,59.2);
  \node[font=\sffamily\tiny, text=aonblue] at (58,56.3) {parse + elab (\code{chg=0})};
  \draw[bluebar] (84,53.5) rectangle (136,59.2);
  \node[font=\sffamily\tiny, text=upfteal] at (110,56.3) {$O(1)$ watermark hit (\code{ver=1})};
  \draw[bluebar] (136,53.5) rectangle (175,59.2);
  \node[font=\sffamily\tiny, text=upfteal] at (155.5,56.3) {$O(1)$ hit (\code{ver=2})};

  \node[anchor=east, font=\sffamily\scriptsize\bfseries, text=timrust] at (30,47.2) {\code{kLow} (\code{u\_timer})};
  \draw[lane] (32,44.2) rectangle (84,49.9);
  \node[font=\sffamily\tiny] at (58,47.0) {sig hash \code{0xA41C} (\code{chg=0})};
  \draw[tealbar] (84,44.2) rectangle (136,49.9);
  \node[font=\sffamily\tiny, text=upfteal] at (110,47.0) {re-lex leaf; hash \code{0xA41C} = same!};
  \draw[rustbar] (136,44.2) rectangle (175,49.9);
  \node[font=\sffamily\tiny, text=timrust] at (155.5,47.0) {new port $\to$ hash \code{0xF920}};

  \node[anchor=east, font=\sffamily\scriptsize\bfseries] at (30,37.8) {SoC + UPF Bind};
  \draw[lane] (32,34.8) rectangle (84,40.5);
  \node[font=\sffamily\tiny] at (58,37.6) {full elab + bind (\code{chg=0})};
  \draw[tealbar] (84,34.8) rectangle (136,40.5);
  \node[font=\sffamily\tiny\bfseries, text=upfteal] at (110,37.6) {EARLY CUTOFF (0 re-elab)};
  \draw[rustbar] (136,34.8) rectangle (175,40.5);
  \node[font=\sffamily\tiny, text=timrust] at (155.5,37.6) {re-elab parent (\code{chg=2})};

  \node[anchor=east, font=\sffamily\scriptsize] at (30,29.8) {\code{EpochArena}};
  \draw[bluebar] (32,27.6) rectangle (84,31.8);
  \node[font=\sffamily\tiny, text=aonblue] at (58,29.7) {Epoch 0 live};
  \draw[tealbar] (84,27.6) rectangle (155,31.8);
  \node[font=\sffamily\tiny, text=upfteal] at (119.5,29.7) {Epoch 1 pinned while \code{snap1} alive $\to$ $O(1)$ drop at refcount 0};
  \draw[rustbar] (155,27.6) rectangle (175,31.8);
  \node[font=\sffamily\tiny, text=timrust] at (165,29.7) {Epoch 2};

  \node[anchor=east, font=\sffamily\scriptsize] at (30,22.8) {Reader \code{snap1}};
  \draw[lane, fill=black!4] (32,20.1) rectangle (84,25.5);
  \node[font=\sffamily\tiny] at (58,22.8) {idle / serving \code{snap0}};
  \draw[bluebar] (84,20.1) rectangle (136,25.5);
  \node[font=\sffamily\tiny, text=aonblue] at (110,22.8) {deep BFS cone on \code{snap1}};
  \draw[redbar] (136,20.1) rectangle (155,25.5);
  \node[font=\sffamily\tiny\bfseries, text=hazred] at (145.5,22.8) {\code{kPendingWrite}};
  \draw[tealbar] (155,20.1) rectangle (175,25.5);
  \node[font=\sffamily\tiny, text=upfteal] at (165,22.8) {retry \code{snap2}};

  \draw[->, draw=hazred, line width=0.6pt] (145.5,20.1) -- (145.5,17.2) -- (53.5,17.2) -- (53.5,14.2);
  \draw[draw=black!65, fill=black!3, rounded corners=1pt] (2,1.5) rectangle (175,14.2);
  \node[anchor=west, font=\sffamily\tiny\bfseries] at (3.5,11.8) {Deterministic \code{-fno-exceptions} Write-Commit \& Cancellation Handshake at $R_2$:};

  \node[draw=timrust, fill=timrust!7, rounded corners=0.8pt, minimum width=29mm, minimum height=6.2mm, font=\sffamily\tiny, align=center] (s1) at (18.5,5.6) {\textbf{1. \code{ApplyChange}}\\[0.3pt]bumps \code{rev++}, \code{kLow}};
  \node[draw=hazred, fill=hazred!7, rounded corners=0.8pt, minimum width=31mm, minimum height=6.2mm, font=\sffamily\tiny, align=center] (s2) at (53.5,5.6) {\textbf{2. Cancel Signal}\\[0.3pt]sets atomic \code{PendingWrite}};
  \node[draw=black!80, fill=white, rounded corners=0.8pt, minimum width=33mm, minimum height=6.2mm, font=\sffamily\tiny, align=center] (s3) at (90.5,5.6) {\textbf{3. \code{SV\_TRY} Unwind}\\[0.3pt]returns \code{Error::kCancelled}};
  \node[draw=aonblue, fill=aonblue!6, rounded corners=0.8pt, minimum width=28mm, minimum height=6.2mm, font=\sffamily\tiny, align=center] (s4) at (126.0,5.6) {\textbf{4. Drop \code{snap1}}\\[0.3pt]Epoch~1 refcount $\to 0$};
  \node[draw=upfteal, fill=upfteal!8, rounded corners=0.8pt, minimum width=26mm, minimum height=6.2mm, font=\sffamily\tiny, align=center] (s5) at (158.5,5.6) {\textbf{5. Free Epoch~1}\\[0.3pt]flat RSS (0 leaks)};

  \draw[->, line width=0.5pt] (s1.east) -- (s2.west);
  \draw[->, line width=0.5pt] (s2.east) -- (s3.west);
  \draw[->, line width=0.5pt] (s3.east) -- (s4.west);
  \draw[->, line width=0.5pt] (s4.east) -- (s5.west);
\end{tikzpicture}
\caption{Lifecycle of two edits on \code{AnalysisHost}. At $R_1$, a comment edit inside \code{kLow} leaf \code{u\_timer.sv} preserves its interface hash (\code{0xA41C}), triggering early cutoff so parent SoC elaboration and UPF binding execute zero work while \code{kHigh} UVM packages validate in $O(1)$. At $R_2$, a port edit triggers cooperative cancellation without C++ exceptions and rotates the \code{EpochArena} so superseded AST/IR memory reclaims in $O(1)$ once \code{snap1} drops.}
\label{fig:edit_trace}
\end{figure*}
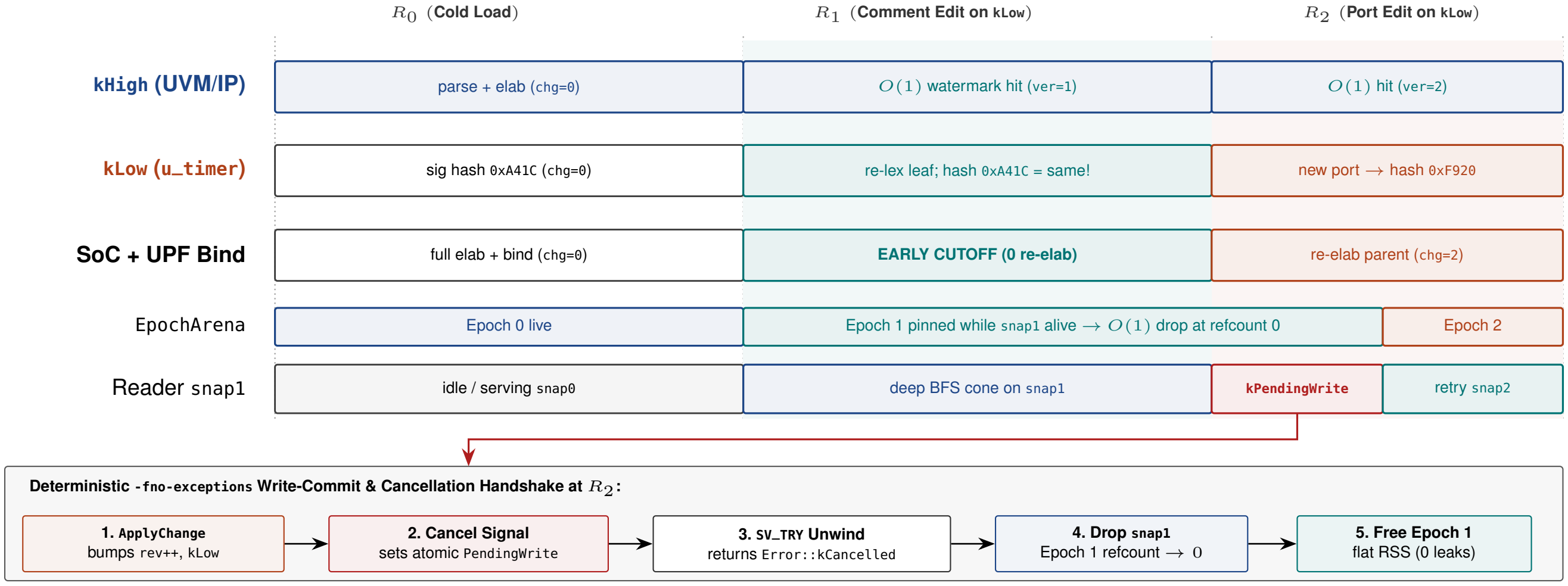

Figure~\ref{fig:edit_trace} traces two edits on \code{soc\_pmu\_timer} to make the interaction concrete. At $R_0$, the host loads 16 \code{kHigh} packages and \code{kLow} leaf \code{u\_timer.sv}, computing the leaf interface signature (\code{0xA41C}) and parent SoC elaboration. At $R_1$, the user inserts a comment into \code{u\_timer.sv}. Three checks run in order:
\begin{enumerate}
  \item \emph{Durability watermark skip:} Because only \code{kLow} changed, every query whose minimum dependency durability is \code{kHigh} validates in $O(1)$ without inspecting inputs.
  \item \emph{Early cutoff with backdating:} \code{iface\_sig} re-lexes \code{u\_timer.sv} and hashes its module/port header back to \code{0xA41C}. Because \code{semantic\_hash} matches $R_0$, \code{Memoize} bumps \code{verified\_at = 1} while preserving \code{changed\_at = 0}.
  \item \emph{Zero downstream recomputation:} Parent SoC elaboration sees unchanged input hash \code{0xA41C} and returns its cached artifact immediately.
\end{enumerate}

At $R_2$, the user adds a new port \code{rst\_n} to \code{u\_timer.sv} while a background reader still traverses a deep cone on \code{snap1}. \code{ApplyChange} atomically raises \code{CancelReason::kPendingWrite} on the previous cancellation source (bottom ribbon of Fig.~\ref{fig:edit_trace}). The background reader exits cleanly on its next \code{SV\_TRY} check with \code{ErrorCode::kCancelled}, drops \code{snap1}, and triggers $O(1)$ destruction of Epoch~1 before retrying on \code{snap2}.

\textbf{Soundness Invariant (Early Cutoff \& Leak Freedom).} Let $q$ be a pure query over \code{VfsSnapshot} with deterministic semantic hash $h_s(q(R))$. If all dependencies of $q$ satisfy $\mathrm{changed\_at}(d) \le \mathrm{verified\_at}(q)$ or $\mathrm{durability}(q) > \mathrm{changed\_durability}(R)$, then $q(R) = q(\mathrm{verified\_at}(q))$ (assuming collision-free 64-bit hashes). After $M$ write commits with $r$ active snapshots, live epochs satisfy $\mathrm{LiveEpochs} \le r + 1$; when all prior snapshots drop ($r = 0$), $\mathrm{LiveEpochs} = 1$.

Now that Layer~0 keeps edits fast, cancellable, and leak-free, the next problem is structural: how do five distinct hardware languages attach data to the same design without mutating RTL or duplicating hierarchies?

\sectionproof{III -- Concurrency, Cutoff \& Epoch Freeing}{%
\code{sv\_query\_test} (7 suites) and \code{sv\_base\_test} (5 suites) check durability skips, early cutoff, \code{kPendingWrite} aborts, and concurrent reader/writer races under Debug, ASan+UBSan, and TSan in \code{gate.sh}. In \code{sdk\_paper\_bench}, a comment-only edit drops query time from \COLDQUERYUS{} (cold) to \EARLYCUTOFFUS{} (\CUTOFFSPEEDUP{} speedup), and \EPOCHITERS{} edit epochs finish with \code{EpochArena::LiveEpochs()} = \EPOCHLIVEEND{} and flat \EPOCHRSSMB{} delta versus \MONORSSMB{} for a monolithic arena.}

\section{Layers 1--2: Canonical Spine, Overlays, and Transactional Refactoring}
\label{sec:layers12}

Every EDA database faces a structural dilemma: if you embed UPF power domains, SDC clocks, SystemRDL register fields, and coverage hit counts directly inside the RTL \code{Net} struct, every new tool bloats core memory and breaks ABI compatibility. If instead you keep five disconnected databases, cross-domain queries devolve into fragile string-matching scripts.

Layers~1 and~2 (\SDKFELOC{} LOC across five frontends plus \SDKIRLOC{} LOC across RTL IR, \code{.svdb}, views, and \code{.svkdb}) resolve this dilemma with the OpenUSD~\cite{pixar_openusd} split between \emph{typed structural identity} (\code{IsA}) and \emph{applied domain overlays} (\code{HasA}).

\subsection{Universal Identity and Pluggable Frontends}
\code{sv::spine::DesignGraph} assigns every elaborated object a canonical slash-delimited path (e.g., \code{/soc\_pmu\_timer/u\_tim/tim\_irq}) mapped to a dense 32-bit \code{EntityId}. Structural kinds remain lean and explicit: \code{kModule}, \code{kInstance}, \code{kPort}, \code{kNet}, \code{kVar}, \code{kProcess}, \code{kMemory}, plus domain anchors (\code{kPowerDomain}, \code{kPowerSwitch}, \code{kIsolationRule}, \code{kScModule}, \code{kScSocket}). Keeping \code{kNet} (multi-driver resolved interconnect) strictly separate from \code{kVar} (procedural storage) avoids the net-versus-variable impedance mismatch observed when lowering SystemVerilog through CIRCT's \code{!hw.inout} type~\cite{eldridge2021circt}.

Five zero-dependency C++23 frontends populate this spine through a uniform frontend contract:
\begin{itemize}
  \item \code{sv::syntax} + \code{sv::sema} (IEEE~1800-2023 SystemVerilog/SVA parser and elaborator);
  \item \code{sv::ir\_power} (IEEE~1801 UPF~3.1 parser and low-power checker);
  \item \code{sv::ir\_sc} (IEEE~1666-2023 SystemC~3.0 and TLM-2.0 parser/emitter);
  \item \code{sv::ir\_sdc} (multi-mode Synopsys SDC clock, I/O delay, and exception parser with glob target matching);
  \item \code{sv::ir\_rdl} (Accellera SystemRDL~2.0 and IEEE~1685 IP-XACT XML register-map parser).
\end{itemize}

\subsection{Applied Domain Overlays and Provenance}
\begin{figure}[t]
\centering
\begin{tikzpicture}[
  x=1mm, y=1mm,
  font=\sffamily\scriptsize,
  >=Stealth,
  tier/.style={rounded corners=1pt, minimum width=43mm, minimum height=5.8mm, font=\sffamily\tiny, align=left, inner xsep=3pt},
  sig/.style={->, draw=black!80, line width=0.5pt}
]
  \node[draw=aonblue, line width=0.7pt, fill=aonblue!6, rounded corners=1.2pt, minimum width=84mm, minimum height=6.4mm, font=\sffamily\tiny, align=center] (ent) at (42,46.5) {
    {\bfseries\color{aonblue}Entity \code{id=17}}: \code{/top/u\_timer/tim\_irq} (\code{kPort}, 1-bit, \code{RTL} untouched)
  };

  \node[tier, draw=black!45, fill=black!3] (t0) at (22,8.0)  {\textbf{0. \code{kFunctionalDefault}}: \code{domain="PD\_TOP"}};
  \node[tier, draw=black!55, fill=black!4] (t1) at (22,15.5) {\textbf{1. \code{kIpSublayer}}: \code{ip.upf} $\to$ \code{"PD\_TIM"}};
  \node[tier, draw=black!65, fill=black!4] (t2) at (22,23.0) {\textbf{2. \code{kSocSublayer}}: \code{soc.upf} $\to$ \code{"PD\_TIM\_ISO"}};
  \node[tier, draw=upfteal, line width=0.75pt, fill=upfteal!10] (t3) at (22,30.5) {{\bfseries\color{upfteal}3. \code{kModeOverlay}}: \code{sleep.upf} $\to$ \code{"PD\_OFF"}};
  \node[tier, draw=timrust, dashed, line width=0.65pt, fill=timrust!6] (t4) at (22,38.0) {{\bfseries\color{timrust}4. \code{kWhatIfOverride}}: \code{(inactive / empty)}};

  \draw[->, draw=aonblue, line width=0.6pt] (-1.5,6.0) -- (-1.5,40.5)
    node[midway, sloped, above=-0.5pt, font=\sffamily\tiny\bfseries, text=aonblue] {Precedence};

  \node[draw=upfteal, line width=0.65pt, fill=upfteal!5, rounded corners=1.2pt, text width=36.0mm, inner sep=2.4pt, font=\sffamily\tiny, align=left] (exp) at (65.5,31.5) {
    {\bfseries\color{upfteal}\code{ExplainValueSource}}\\[1pt]
    \textbf{Winner:} \code{"PD\_OFF"}\\
    \textbf{Layer:} \code{sleep.upf} (tier 3)\\
    \textbf{Shadowed:} \code{soc.upf} (2), \code{ip.upf} (1), default (0)
  };

  \node[draw=hazred, line width=0.65pt, fill=hazred!6, rounded corners=1.2pt, text width=36.0mm, inner sep=2.4pt, font=\sffamily\tiny, align=left] (haz) at (65.5,12.5) {
    {\bfseries\color{hazred}\code{FindPowerCrossings}}\\[1pt]
    \code{tim\_irq} (\code{PD\_OFF}) $\to$ \code{fabric} (\code{PD\_AON}):\\
    \code{has\_isolation = false}\\
    {\color{hazred}\textbf{FLAG: unisolated crossing}}
  };

  \draw[sig, draw=upfteal] (t3.east) -- (exp.west);
  \draw[->, draw=black!45, densely dotted, line width=0.45pt] (t2.east) -- ([yshift=-4mm]exp.west);
  \draw[->, draw=black!45, densely dotted, line width=0.45pt] (t1.east) -- ([yshift=-6.5mm]exp.west);
  \draw[sig, draw=hazred] (exp.south) -- (haz.north);
\end{tikzpicture}
\caption{OpenUSD-style applied domain overlay stack on \code{/top/u\_timer/tim\_irq}. Higher tiers override lower tiers non-destructively while \code{ExplainValueSource} exposes both the winning opinion and every shadowed source, feeding \code{FindPowerCrossings} without mutating RTL nodes.}
\label{fig:overlay_lattice}
\end{figure}
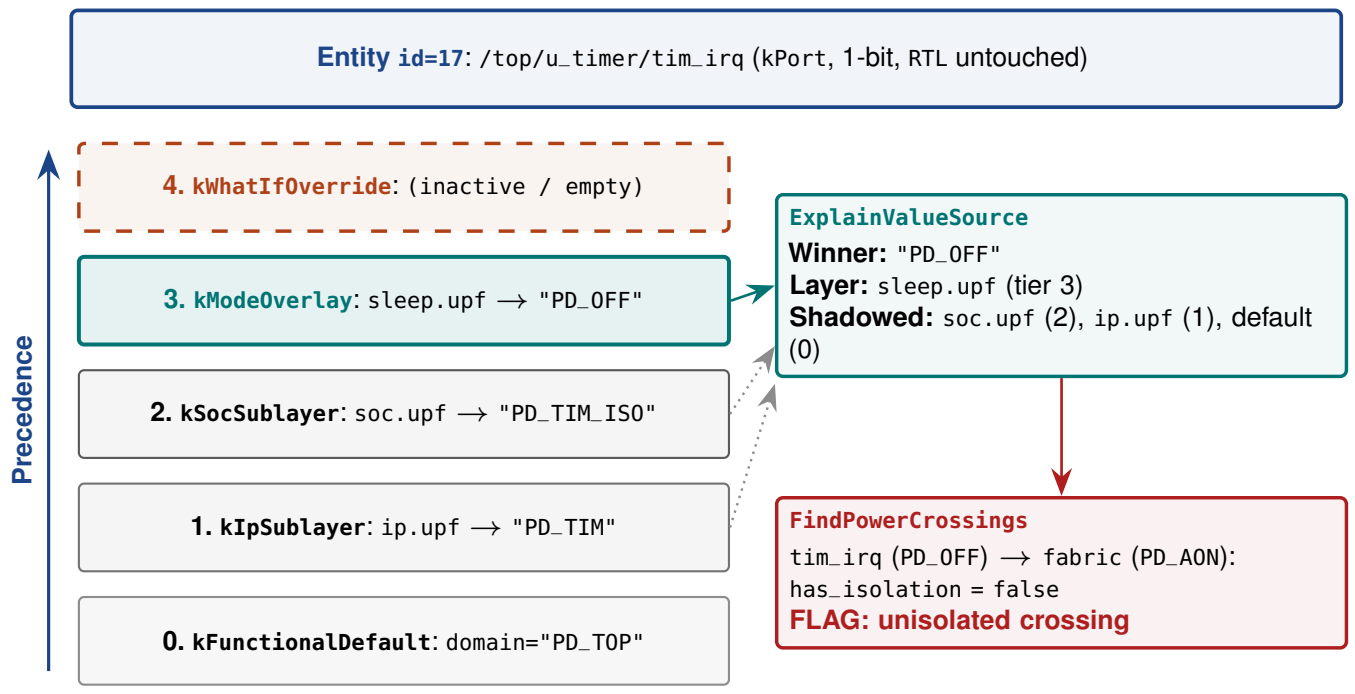

Instead of mutating RTL nodes, each non-RTL frontend attaches typed opinions keyed by \code{(EntityId, schema, property)} onto an \code{OverlayRegistry} ordered by five deterministic precedence tiers:
{\small
\begin{equation}
\begin{aligned}
  \code{kFunctionalDefault} &< \code{kIpSublayer} < \code{kSocSublayer} \\
                            &< \code{kModeOverlay} < \code{kWhatIfOverride}.
\end{aligned}
  \label{eq:lattice}
\end{equation}
}
Multi-mode domains (such as \code{sdc.clock:func} versus \code{sdc.clock:scan}) attach as named multi-apply schemas without colliding. Figure~\ref{fig:overlay_lattice} shows how \code{ExplainValueSource} resolves \code{upf.power\_domain.domain} on \code{tim\_irq}: \code{sleep.upf} (tier~3) wins with \code{"PD\_OFF"} while explicitly returning the three shadowed layers (\code{soc.upf}, \code{ip.upf}, and \code{default}). \code{FindPowerCrossings()} then inspects every \code{"drives"} edge whose resolved endpoint domains differ and flags unisolated crossings (\code{has\_isolation = false}).

\textbf{Determinism Invariant (Overlay Lattice).} Within each tier of Eq.~\eqref{eq:lattice}, layers receive strictly monotonic \code{layer\_id}s, inducing a strict total order on pairs $(\mathrm{precedence}, \mathrm{layer\_id})$. Therefore, for every entity $e$ and key $(s, p)$, resolution selects a unique maximum opinion independently of query order, and \code{ExplainValueSource}$(e, s, p)$ partitions the opinion set into the unique winner plus all strictly lower-ranked shadowed opinions.

\subsection{Word-Level RTL IR, \code{.svdb} v2, Views, and \code{AtomicChange}}
Downstream engines need more than hierarchy. Layer~2 provides four focused components:
\begin{enumerate}
  \item \textbf{Word-level SSA \code{sv::ir\_rtl::Netlist}:} Lowers elaborated RTL into typed combinational/sequential cells with a concept-based \code{PassManager}, \code{PreservedAnalyses}, \code{VerifyTopologyPass}, and BTOR2/JSON emitters.
  \item \textbf{Immutable \code{.svdb} v2 \& \code{.svkdb}:} Serializes snapshots, overlays, and causal trace sidecars into mmap-friendly containers joined solely by \code{EntityId}, while \code{sv::kdb} emits \code{svlang-informal-bundle/v1} formal bundles and replays \code{informalw 1} witnesses.
  \item \textbf{Hydra-style \code{MergingViewIndex} \& \code{ArtifactCache}:} Composes static \code{DesignGraph} slices, active overlays, and dynamic trace values on demand for interactive GUIs via a host-agnostic \code{UiBridge}, backed by a content-addressed DICE-style cache.
  \item \textbf{Macro-aware \code{AtomicChange}:} Converts static lint fixes or AI edits into transactional multi-file patches over immutable \code{VfsSnapshot}s. Before committing, \code{Preview} checks byte-range overlaps, rejects any edit that erases a preprocessor macro invocation (\code{drops\_macro\_call} on \code{\textasciigrave IRQ\_EN} in Fig.~\ref{fig:motivating_code}a), and speculatively re-parses the patched buffer (\code{introduces\_parse\_error}). Either every file validates or zero files commit.
\end{enumerate}

With a verified multi-domain spine in C++23, one bottleneck remains: how do Python data scientists, Rust formal engines, TypeScript IDEs, and AI agents consume this spine safely without C++ ABI lock-in or JSON bottlenecks? Layer~3 solves that boundary.

\sectionproof{IV -- Multi-Domain Spine, Lattice \& Macro-Safe Refactoring}{%
Eight C++23 CTest suites (\code{sv\_syntax\_sema\_test}, \code{sv\_ir\_rtl\_test}, \code{sv\_power\_kdb\_test}, \code{sv\_spine\_plugin\_test}, \code{sv\_refactor\_test}, \code{sv\_db\_test}, \code{sv\_systemc\_test}, \code{sv\_sdc\_rdl\_test}) and \code{sv\_views\_dap\_wcp\_test} pass under Debug, ASan+UBSan, TSan, and Release. \code{RunFiveFormatProof} ingests SV, UPF, SDC, RDL, and SystemC into one graph, reports 3 shadowed layers, flags the unisolated crossing, and blocks \code{drops\_macro\_call}.}

\section{Layers 3--4: Dual-Plane Polyglot ABI, Plugins, and Protocol Servers}
\label{sec:layers34}

Exposing a C++ compiler directly to Python, Rust, or third-party plugins breaks on the first compiler upgrade. C++ standard-library layouts, vtable ABIs, and exception tables vary across compilers and build modes. Serializing everything through JSON solves binary coupling but replaces it with a serialization wall: formatting, copying, and reparsing 50,000 design entities stalls both Python analytics and Model Context Protocol (MCP) stdio pipes.

\begin{figure}[t]
\centering
\begin{tikzpicture}[
  x=0.94mm, y=1mm,
  font=\sffamily\scriptsize,
  >=Stealth,
  box/.style={rounded corners=1pt, align=center, font=\sffamily\tiny}
]
  \node[anchor=west, font=\sffamily\scriptsize\bfseries, text=hazred] at (0.5,43.0) {(a) Conventional Single-Plane JSON / Text Serialization};
  \node[box, draw=aonblue, fill=aonblue!5, minimum width=17mm, minimum height=7.5mm] (j1) at (9.5,36.5) {C++ Graph\\(SoA buffers)};
  \node[box, draw=hazred, fill=hazred!7, minimum width=21mm, minimum height=7.5mm] (j2) at (32.5,36.5) {Format JSON\\+ escape strings};
  \node[box, draw=hazred, fill=hazred!7, minimum width=18mm, minimum height=7.5mm] (j3) at (56.0,36.5) {Copy over\\FFI / stdio};
  \node[box, draw=timrust, fill=timrust!6, minimum width=16mm, minimum height=7.5mm] (j4) at (77.0,36.5) {Parse into\\Py/Rust objs};
  \draw[->, draw=hazred, line width=0.55pt] (j1.east) -- (j2.west);
  \draw[->, draw=hazred, line width=0.55pt] (j2.east) -- (j3.west);
  \draw[->, draw=hazred, line width=0.55pt] (j3.east) -- (j4.west);

  \draw[densely dashed, draw=black!30, line width=0.45pt] (0,29.5) -- (86,29.5);

  \node[anchor=west, font=\sffamily\scriptsize\bfseries, text=upfteal] at (0.5,25.8) {(b) \code{svlang-sdk} Dual-Plane Boundary (\code{libsvlang\_sdk\_c} + Arrow)};

  \node[box, draw=timrust, fill=timrust!7, minimum width=23mm, minimum height=7.2mm] (c1) at (12.5,19.2) {\textbf{Control Plane}\\opaque \code{svsdk\_*\_t}};
  \node[box, draw=timrust, fill=white, line width=0.6pt, minimum width=26mm, minimum height=7.2mm] (c2) at (43.5,19.2) {\CABISYMBOLS{} C11 symbols\\0 \code{\_Z*} (\code{abi\_gate.sh})};
  \node[box, draw=aonblue, fill=aonblue!5, minimum width=19mm, minimum height=7.2mm] (c3) at (74.5,19.2) {C++23 / Py /\\Rust / TS host};
  \draw[<->, draw=timrust, line width=0.55pt] (c1.east) -- (c2.west);
  \draw[<->, draw=timrust, line width=0.55pt] (c2.east) -- (c3.west);

  \node[box, draw=upfteal, fill=upfteal!8, minimum width=23mm, minimum height=8.2mm] (d1) at (12.5,7.4) {\textbf{Data Plane}\\6-col Arrow Struct};
  \node[box, draw=upfteal, fill=upfteal!4, line width=0.7pt, minimum width=26mm, minimum height=8.2mm] (d2) at (43.5,7.4) {\code{ArrowSchema}/\code{Array}\\ptr handoff + \code{release()}};
  \node[box, draw=upfteal, fill=upfteal!9, minimum width=19mm, minimum height=8.2mm] (d3) at (74.5,7.4) {PyArrow /\\Polars / \code{arrow-rs}};
  \draw[->, draw=upfteal, line width=0.75pt] (d1.east) -- (d2.west);
  \draw[->, draw=upfteal, line width=0.75pt] (d2.east) -- (d3.west);

  \draw[->, draw=upfteal, densely dashed, line width=0.45pt] (d3.south) -- (74.5,0.4) -- (12.5,0.4) -- (d1.south);
  \node[fill=white, inner sep=1pt, font=\sffamily\tiny, text=upfteal] at (43.5,0.4) {owner \code{release()} frees backing buffers (0 copies)};
\end{tikzpicture}
\caption{Dual-plane polyglot boundary in Layer~3. (a)~Traditional text/JSON bridges pay stringify, copy, and parse overhead on every bulk query. (b)~\code{libsvlang\_sdk\_c} restricts the ABI firewall to \CABISYMBOLS{} opaque-handle C11 functions while bulk entity tables cross via header-only Apache Arrow C Data Interface structs with zero buffer copies and deterministic \code{release()} ownership.}
\label{fig:dual_plane}
\end{figure}
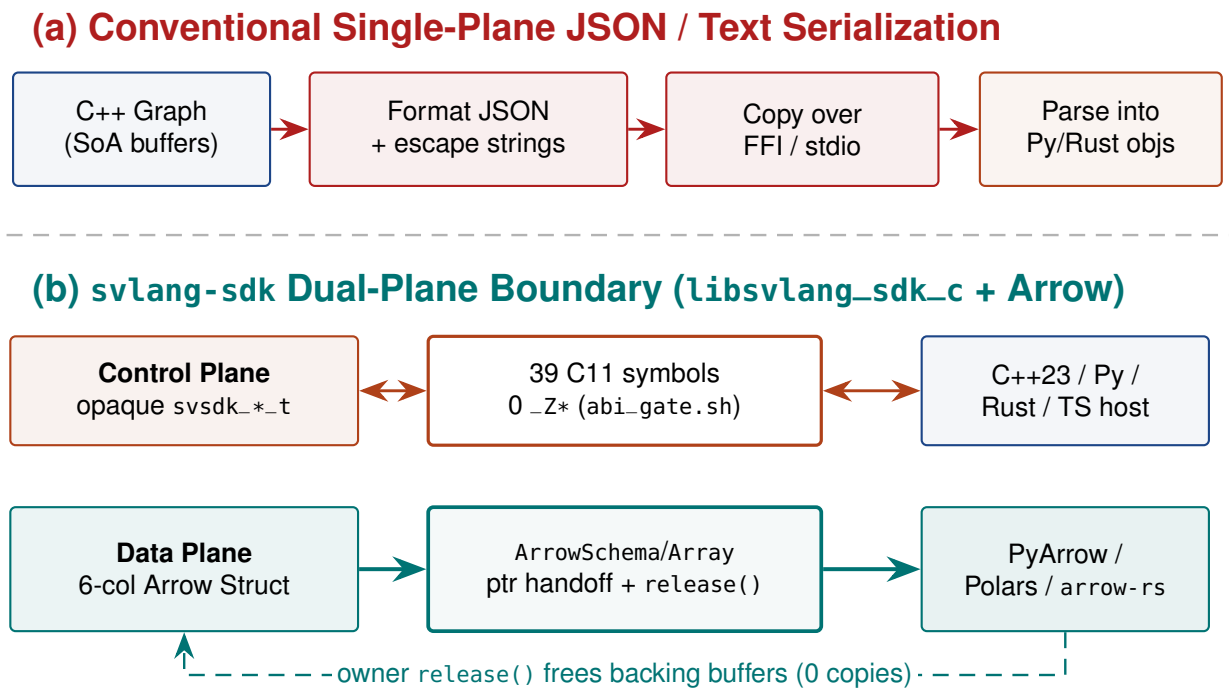

Layer~3 (\SDKABILOC{} LOC in \code{abi/c} plus \SDKBINDLOC{} LOC across C++23, Python, Rust, and TypeScript bindings) splits the boundary into two orthogonal planes (Fig.~\ref{fig:dual_plane}).

\subsection{Control Plane: Frozen v1.1 C11 ABI and 6-SPI Microkernel}
\code{libsvlang\_sdk\_c} exports exactly \CABISYMBOLS{} C11 functions prefixed \code{svsdk\_*} over opaque handles (\code{svsdk\_host\_t}, \code{svsdk\_snapshot\_t}, \code{svsdk\_graph\_t}, \code{svsdk\_change\_t}, \code{svsdk\_registry\_t}, \code{svsdk\_error\_t}). Ownership follows strict MLIR-style naming: \code{\_create}/\code{\_take} transfer heap ownership to the caller, \code{\_get} borrows tied to parent handle lifetime, and \code{\_destroy} frees inside the exact module allocator that allocated the object. Every call returns a 32-bit \code{svsdk\_status\_t} (\code{SVSDK\_OK} through \code{SVSDK\_ERR\_INTERNAL}); zero C++ exceptions ever cross the boundary.

Extensions register via \code{PluginRegistry} (\code{sv::plugin}) and the versioned C11 vtable struct \code{svsdk\_plugin\_descriptor\_v1} across six Service Provider Interfaces (SPIs): \code{kFrontend}, \code{kOverlaySchema}, \code{kPass}, \code{kBackend}, \code{kSidecar}, and \code{kProjection}. Plugins execute in deterministic sorted-\code{id} order, and core SDK libraries contain zero raw \code{dlopen}, \code{fork}, or \code{system} calls; dynamic loading runs exclusively through host-injected loader callbacks.

\subsection{Data Plane: Header-Only Apache Arrow C Data Interface}
Bulk queries bypass JSON entirely. \code{svsdk/arrow\_abi.h} embeds only the standard two-struct \code{ARROW\_C\_DATA\_INTERFACE} (\code{ArrowSchema} and \code{ArrowArray})~\cite{apache_arrow_c_abi} with zero third-party link dependencies. Calling \code{svsdk\_graph\_export\_entities\_arrow} populates a six-column StructArray (\code{entity\_id}, \code{parent\_id}, \code{kind}, \code{name}, \code{path}, \code{width}) backed by contiguous buffers and a self-contained \code{release()} callback. Python consumers import the table zero-copy via the Arrow PyCapsule protocol (\code{\_\_arrow\_c\_array\_\_}) into PyArrow, Polars, or DuckDB; Rust consumers read the same buffers via \code{svlang-sdk-sys}.

\subsection{Layer 4: Uniform LSP, Native MCP 2026-07-28, DAP, and WCP}
Because Layers~0--3 are pure, cancellable, and host-isolated, every developer or agent interface becomes a thin adapter (\SDKTOOLSLOC{} LOC total across \code{tools/} and \code{apps/cli}):
\begin{itemize}
  \item \textbf{LSP~3.17 (\code{sv::lsp}):} Streams diagnostics and \code{AtomicChange} quickfixes from \code{AnalysisSnapshot} with automatic \code{kCancelled} retry on new keystrokes.
  \item \textbf{Native MCP~2026-07-28 (\code{sv::mcp}):} Exposes 15 DB-free built-in tools plus a \code{RegisterTool} extension hook over newline-delimited JSON-RPC~2.0. Four safety contracts are enforced architecturally rather than by prompt hints: (1)~when \code{ToolSpec::read\_only == true}, \code{WorkspaceContext::host} and \code{mutable\_plugins} are unconditionally \code{nullptr}, so the handler sees only an immutable \code{AnalysisSnapshot}; (2)~every hierarchy, cone, and lint response enforces explicit \code{budget\_bytes} truncation so stdio pipes never hit megabyte drop thresholds; (3)~\code{tools/list} returns tools in deterministic sorted order for LLM prompt-cache stability; and (4)~long-running builds upgrade into durable \code{io.modelcontextprotocol/tasks} tracked in \code{TaskStore} and wired to \code{notifications/cancelled}.
  \item \textbf{DAP~v1.71 and Surfer WCP (\code{sv::dap\_wcp}):} Drives single-step trace debugging and cross-probing with Surfer~\cite{surfer_wcp} or desktop studios over the same canonical path space.
\end{itemize}

Having locked down the core, overlays, and polyglot boundary, we now examine how real large engines and sub-150-line frontend scripts build on top of them.

\sectionproof{V -- ABI Firewall, Zero-Copy Handshake \& MCP Contracts}{%
\code{scripts/abi\_gate.sh} compiles \code{arrow\_abi.h}, \code{plugin\_abi.h}, and \code{c\_api.h} under strict C11 and C++23 (\code{-Wall -Wextra -Wpedantic -Werror}) and audits \code{libsvlang\_sdk\_c.dylib}: exactly \CABISYMBOLS{} exported \code{svsdk\_*} symbols and 0 leaked C++ \code{\_Z*} symbols. Binding suites pass across Python (\PYTESTS{}/\PYTESTS{}, including PyCapsule zero-copy), Rust (\RUSTTESTS{}/\RUSTTESTS{}, including \code{repr(C)} layout assertions), TypeScript (\TSTESTS{}/\TSTESTS{} over live \code{svlang-cpp mcp} 2026-07-28 and WCP), and C++23 (\code{sv\_c\_api\_test}, \code{sv\_mcp\_test}, \code{sv\_views\_dap\_wcp\_test}).}

\section{Tool Adoption and VLSI Frontend Problem Taxonomy}
\label{sec:ecosystem}

An EDA SDK earns its keep only if it shrinks both large verification engines and small everyday sign-off scripts. We first audit three real production systems in our ecosystem with strict ground-truth boundaries, then map seven recurring VLSI frontend problem statements onto small and large tools built on \code{svlang-sdk}.

\subsection{Large Production Tools: Implemented Reuse vs. Consolidation Seams}

\begin{table}[t]
\centering
\caption{Production Tool Integration Matrix (Verified Commits)}
\label{tab:large_tools}
\scriptsize
\setlength{\tabcolsep}{3.0pt}
\begin{tabularx}{\columnwidth}{@{}p{2.0cm} p{1.55cm} >{\raggedright\arraybackslash}X@{}}
\toprule
Tool (Commit) & Footprint & Verified SDK Boundary Today \\
\midrule
\code{svlang-lint}/\code{lsp} (\code{\SVLANGCOMMIT{}}) & \SDKTOOLSLOC{} C++ / \SVLANGRUSTLOC{} Rust & Native Layer~0--4 consumer (\LINTRULES{} lint rules, LSP~3.17, MCP~2026-07-28, DAP/WCP); differential-tested against Rust \code{svlang}. \\
\code{sv++} Simulator (\code{\SVPPCOMMIT{}}) & \SVPPLOC{} C++23 & Direct \code{find\_package(svlang)} (\code{sv::base}, \code{syntax}, \code{sema}, \code{ir\_power}); deleted \SVPPDELLOC{} lines of \code{libs/svpp\_lang} in \code{\SVPPDELCOMMIT{}}; \SVPPCTESTS{}/\SVPPCTESTS{} CTests + \code{cocotb}/\code{pyuvm}. \\
\code{InFormal} FPV (\code{\INFCOMMIT{}}) & \INFLOC{} Rust (\INFCRATES{} crates) & Links Rust \code{svlang} crates via \code{informal-svlang} (\INFSVLLOC{} LOC) and reads \code{svlang-informal-bundle/v1}; retains \INFUPFLOC{} LOC \code{informal-upf} and \INFMCPLOC{} LOC \code{informal-mcp} (\INFDUPTOTAL{} LOC consolidation seam). \\
\bottomrule
\end{tabularx}
\end{table}

Table~\ref{tab:large_tools} reports the exact integration state across our three large tools without overclaiming:
\begin{enumerate}
  \item \textbf{\code{svlang-lint}, \code{svlang-lsp}, and \code{svlang-cpp} (\code{\SVLANGCOMMIT{}}):} Run directly on Layers~0--4, implementing \LINTRULES{} static SystemVerilog/UVM/RTL/SVA lint rules, macro-safe \code{AtomicChange} autofixes, LSP~3.17, and native MCP~2026-07-28.
  \item \textbf{\code{sv++} (\code{\SVPPCOMMIT{}}, \SVPPLOC{} LOC):} Our IEEE~1800-2023 SystemVerilog + UVM~1.2 + SystemC~3.0 + UPF~3.1 + VPI/\code{cocotb}/\code{pyuvm} simulator and desktop workbench links \code{sv::base}, \code{sv::syntax}, \code{sv::sema}, and \code{sv::ir\_power} directly via \code{find\_package(svlang)}. In commit \code{\SVPPDELCOMMIT{}}, switching onto the shared spine deleted 35 files (\SVPPDELLOC{} lines) of duplicated \code{libs/svpp\_lang/} lexer, parser, and elaborator code while keeping all \SVPPCTESTS{} CTests green.
  \item \textbf{\code{InFormal} (\code{\INFCOMMIT{}}, \INFLOC{} LOC across \INFCRATES{} Rust crates~\cite{kubavat2026informal}):} Currently consumes our pure-Rust \code{svlang} crates directly and reads \code{svlang-informal-bundle/v1} containers emitted by \code{sv::kdb}. Auditing its workspace reveals \INFDUPTOTAL{} lines of parallel frontend infrastructure: \INFUPFLOC{} lines in \code{informal-upf}, \INFSVLLOC{} lines in \code{informal-svlang} (structural cones, bus grouping, RAL extraction), and \INFMCPLOC{} lines in \code{informal-mcp}. Those three crates define the exact multi-language consolidation target unlocked by \code{libsvlang\_sdk\_c} and the safe Rust \code{svlang-sdk} crate.
\end{enumerate}

\subsection{VLSI Frontend Problem Taxonomy: Small Tools vs. Large Engines}
Between full simulators and formal provers lies a wide band of project-specific frontend checks that teams abandon because standing up a parser takes months. Table~\ref{tab:taxonomy} organizes recurring VLSI frontend flow problems across seven stages and shows how \code{svlang-sdk} turns each stage into both a compact small tool ($<$\SMALLTOOLMAXLOC{} LOC) and a scalable large engine.

\begin{table*}[t]
\centering
\caption{VLSI Frontend Flow Problem Statements Mapped to Small Polyglot Tools and Large EDA Engines on \code{svlang-sdk}}
\label{tab:taxonomy}
\scriptsize
\setlength{\tabcolsep}{3.5pt}
\begin{tabularx}{\textwidth}{@{}p{2.3cm} p{3.8cm} p{4.1cm} p{3.6cm} p{2.9cm}@{}}
\toprule
Frontend Stage & Recurring Problem Statement & Small Tools (50--500 LOC, Layer 3--4) & Large Engines (10K--160K LOC, Layer 0--2) & Enabling SDK Primitives \\
\midrule
1. Authoring \& Refactoring & Macro-heavy SV breaks regex scripts; batch re-elab stalls IDEs; unsafe fixes corrupt \code{\textasciigrave define} calls~\cite{bessey2010billion}. & Port-map drift checker; bus auto-stitcher; site-specific C11 lint plugin (\CPLUGINLOC{} LOC); macro-safe fix CLI. & Full IDE LSP server (\code{svlang-lsp}); multi-file refactoring engine; shared workspace daemon. & Lossless CST, \code{AnalysisHost} durability + cutoff, \code{AtomicChange}. \\
2. Multi-Domain Intent (SV/UPF/SDC/RDL) & Five isolated parsers cause silent domain override drift, stale SDC targets, and CSR reset mismatches. & Python/PyArrow UPF crossing auditor (\PYAUDITLOC{} LOC); C++23 SDC+RDL drift auditor (\DRIFTAUDITLOC{} LOC); provenance query CLI. & Multi-domain SoC elaborator and unified static low-power/timing/CSR signoff suite. & \code{CanonicalPath}/\code{EntityId}, Applied Overlays, \code{ExplainValueSource}. \\
3. Static Signoff (Lint / CDC / RDC) & Proprietary linters block custom rules; structural cone and clock-domain passes get re-coded per tool~\cite{cummings2008cdc}. & Arrow/Polars CDC crossing extractor; latch/width/X-optimism gate; reset-topology checker; waiver auditor. & Static verification suite (\code{svlang-lint}, \LINTRULES{} rules) + structural CDC/RDC engine. & \code{DesignGraph} cones, SSA \code{Netlist}/\code{PassManager}, 6-SPI \code{PluginRegistry}. \\
4. Dynamic Sim \& Co-Simulation & Separate SV, UPF, and SystemC parsers cause ESL-to-RTL skew; Python/VPI glue breaks across simulators. & \code{cocotb}/\code{pyuvm} harness scaffolder; SystemC$\leftrightarrow$SV port-width checker; sim-vs-RDL trace checker. & IEEE 1800+UVM+UPF+SystemC simulator (\code{sv++}); power-aware ESL sim (\code{systemc-lp}~\cite{kubavat2026systemclp}). & Shared \code{sv::syntax}/\code{sema}/\code{ir\_power}/\code{ir\_sc}, \code{.svdb} v2. \\
5. Formal \& Equivalence (FPV / SEC) & Formal tools re-implement frontends and UPF models; BTOR2 witnesses lose RTL/UPF provenance~\cite{niemetz2018btor2}. & RDL-to-SVA CSR property generator; cone complexity estimator; witness-to-RTL blame mapper. & Multi-engine FPV (\code{InFormal}: BMC/IC3/CAR, CSR/LP/SEC apps); SystemC$\leftrightarrow$RTL EC (\code{svcc}~\cite{kubavat2026svcc}). & Word-level \code{sv::ir\_rtl}, \code{.svkdb}/\code{informalw 1}, Safe Rust \code{svlang-sdk}. \\
6. Coverage \& Signoff Analytics & Simulation UCIS~\cite{accellera_ucis}, formal proofs, and lint waivers sit in incompatible silos; JSON stalls data tools. & Spec-to-SVA traceability checker; coverage-hole reachability ranker; DuckDB/Polars regression triage script. & Unified verification signoff database joining UCIS, formal verdicts, and waivers by \code{EntityId}. & Arrow C Data Interface (zero-copy), \code{.svdb} out-of-band sidecars. \\
7. Debug \& Agentic AI Flows & Opaque KDB/FSDB locks out open GUIs; naive MCP tools drop stdio sessions on $>$10\,MiB payloads or mutate RTL unsafely. & Bounded MCP CEX/X-origin triage helper; speculative PR review bot; WCP signal-group launcher. & Desktop/web debug studio (\code{SV++.app}, Surfer WCP~\cite{surfer_wcp}) + multi-tool agent server. & \code{MergingViewIndex}, \code{UiBridge}, MCP~2026-07-28 + \code{TaskStore}, DAP/WCP. \\
\bottomrule
\end{tabularx}
\end{table*}

\subsection{Compact Small-Tool Proof Listing}
Figure~\ref{fig:small_tool_code} condenses our runnable \PYAUDITLOC{}-line Python small tool (\code{upf\_crossing\_audit.py}). With zero build steps and zero C++ headers, it imports the elaborated \code{DesignGraph} zero-copy into PyArrow via \code{\_\_arrow\_c\_array\_\_}, applies a non-destructive \code{what\_if\_sleep} overlay, and queries \code{ExplainValueSource} and \code{power\_crossings()}.

\begin{figure}[t]
\centering
\begin{lstlisting}[language=Python]
import pyarrow as pa
from svlang_sdk import Durability, Host

with Host() as host:
  host.set_file("rtl/soc_pmu_timer.sv", SV_RTL, Durability.LOW)
  host.set_file("power/soc.upf", UPF_INTENT, Durability.LOW)
  with host.take_snapshot() as snap:
    with snap.build_graph("soc_pmu_timer") as g:
      pa_arr = pa.array(g.entities_arrow())  # zero-copy PyCapsule
      ids = dict(zip(pa_arr.field("name").to_pylist(),
                     pa_arr.field("entity_id").to_pylist()))
      g.apply_overlay_str(ids["tim_irq_net"], "what_if_sleep",
                          "upf.power_domain", "domain", "PD_OFF")
      prov = g.explain_overlay(ids["tim_irq_net"],
                               "upf.power_domain", "domain")
      crossings = g.power_crossings()
\end{lstlisting}
\vspace{-4pt}
\caption{Condensed excerpt of \code{bench/small\_tools/upf\_crossing\_audit.py} (\PYAUDITLOC{} LOC total). Zero C++ compilation is required; \code{pa.array(g.entities\_arrow())} borrows the SDK's C buffers zero-copy via the Arrow PyCapsule protocol.}
\label{fig:small_tool_code}
\end{figure}

Table~\ref{tab:taxonomy} and Fig.~\ref{fig:small_tool_code} claim that one spine scales from 68-line scripts to 159K-line verifiers without sacrificing performance or memory safety. Section~\ref{sec:eval} puts every one of those claims to direct measurement.

\sectionproof{VI -- Production Reuse \& Four Executed Small Tools}{%
All four small-tool proofs build and pass against installed \code{svlang-sdk} (\code{\SVLANGCOMMIT{}}): \code{c\_abi\_smoke/main.c} (\CSMOKELOC{} LOC, C11), \code{c\_plugin/custom\_plugin.c} (\CPLUGINLOC{} LOC, C11 plugin authoring overlays), \code{upf\_crossing\_audit.py} (\PYAUDITLOC{} LOC, Python + PyArrow, returning \code{winner\_domain="PD\_OFF"} and 5 checked crossings), and \code{sdc\_rdl\_drift\_audit.cpp} (\DRIFTAUDITLOC{} LOC, C++23, catching 1 stale SDC target \code{ghost\_clk} and 1 missing RDL CSR \code{SHADOW\_STAT}). Large-tool metrics pin directly to \code{svpp} commit \code{\SVPPDELCOMMIT{}} (\code{-16,351} lines) and \code{InFormal} commit \code{\INFCOMMIT{}}.}

\section{Empirical Evaluation}
\label{sec:eval}

Every quantitative claim in this section is emitted directly into \code{generated/numbers.tex} by \code{bench/run\_all\_proofs.py} on \ARCHINFO{} (Python~3.13.5, PyArrow~21.0, Rust~1.100.0, Node.js~v26.13.1) against clean \code{svlang} commit \code{\SVLANGCOMMIT{}}. We test four research questions.

\subsection{RQ1: Gate Integrity, Sanitizer Cleanliness, and Polyglot Parity}
Table~\ref{tab:gates} lists the full verification matrix run before freezing any paper number. All seven stages of \code{sdk/scripts/gate.sh} pass on \code{\SVLANGCOMMIT{}}: \code{clang-format} and acyclic \code{\#include} DAG checks, Debug build with \code{CMAKE\_VERIFY\_INTERFACE\_HEADER\_SETS=ON} and \code{-Werror -fno-exceptions -fno-rtti}, \code{clang-tidy}, ASan+UBSan, TSan, Release, \code{abi\_gate.sh} (\CABISYMBOLS{} \code{svsdk\_*} symbols, 0 leaked \code{\_Z*} symbols), and standalone \code{cmake --install} + \code{find\_package} consumption by both C11 examples. All three foreign-language binding suites pass against the same shared library: Python (\PYTESTS{}/\PYTESTS{}, 12\,ms), Rust (\RUSTTESTS{}/\RUSTTESTS{}, including \code{repr(C)} ABI struct verification), and TypeScript (\TSTESTS{}/\TSTESTS{} over live \code{svlang-cpp mcp} and WCP, 255\,ms).

\begin{table}[t]
\centering
\caption{Verification Gates Executed on Clean \code{svlang} Commit \code{\SVLANGCOMMIT{}}}
\label{tab:gates}
\scriptsize
\setlength{\tabcolsep}{3.5pt}
\begin{tabularx}{\columnwidth}{@{}l l r X@{}}
\toprule
Gate / Suite & Toolchain / Mode & Result & Verified Property \\
\midrule
\code{gate.sh [1/7]} & \code{clang-format} + DAG & Pass & Zero circular layer deps; zero 3rd-party runtime libs \\
\code{gate.sh [2/7]} & Debug + Header Sets & \SDKCTESTS{}/\SDKCTESTS{} & \code{-Werror -fno-exceptions -fno-rtti} self-contained headers \\
\code{gate.sh [3/7]} & \code{clang-tidy} & Pass & Static C++23 hygiene across all 68 translation units \\
\code{gate.sh [4--5/7]} & ASan+UBSan, TSan, Rel & \SDKCTESTS{}/\SDKCTESTS{} & Zero memory errors, UB, or concurrent snapshot races \\
\code{abi\_gate.sh [6/7]} & C11 + C++23 + \code{nm} & \CABISYMBOLS{} / 0 & \CABISYMBOLS{} \code{svsdk\_*} symbols; 0 leaked C++ \code{\_Z*} symbols \\
\code{install [7/7]} & \code{find\_package} + C11 & 2/2 & Standalone \code{c\_abi\_smoke} \& \code{c\_plugin} pass \\
Python SDK & \code{ctypes} + PyArrow 21 & \PYTESTS{}/\PYTESTS{} & All \CABISYMBOLS{} symbols bound; zero-copy PyCapsule + \code{.svdb} \\
Rust SDK & \code{cargo test} (1.100) & \RUSTTESTS{}/\RUSTTESTS{} & Safe RAII, \code{repr(C)} layouts, custom \code{extern "C"} plugin \\
TypeScript SDK & \code{node --test} (v26) & \TSTESTS{}/\TSTESTS{} & Live MCP~2026-07-28 \code{TaskStore}, \code{AbortSignal}, WCP \\
\bottomrule
\end{tabularx}
\end{table}

\subsection{RQ2: Incremental Early Cutoff and Epoch Memory Stability}
We load 16 \code{kHigh} vendor/UVM packages plus one \code{kLow} leaf module (\code{u\_timer.sv}) into \code{AnalysisHost} and take median timings over 25 repetitions. Cold parsing and parent elaboration takes \COLDQUERYUS{}. Inserting a comment into \code{u\_timer.sv} re-hashes the leaf port interface, hits early cutoff, skips all 16 \code{kHigh} packages and parent elaboration, and finishes in \EARLYCUTOFFUS{} (\CUTOFFSPEEDUP{} speedup). Adding a new port \code{rst\_n} changes the interface hash and re-runs parent elaboration cleanly in \PORTEDITUS{}.

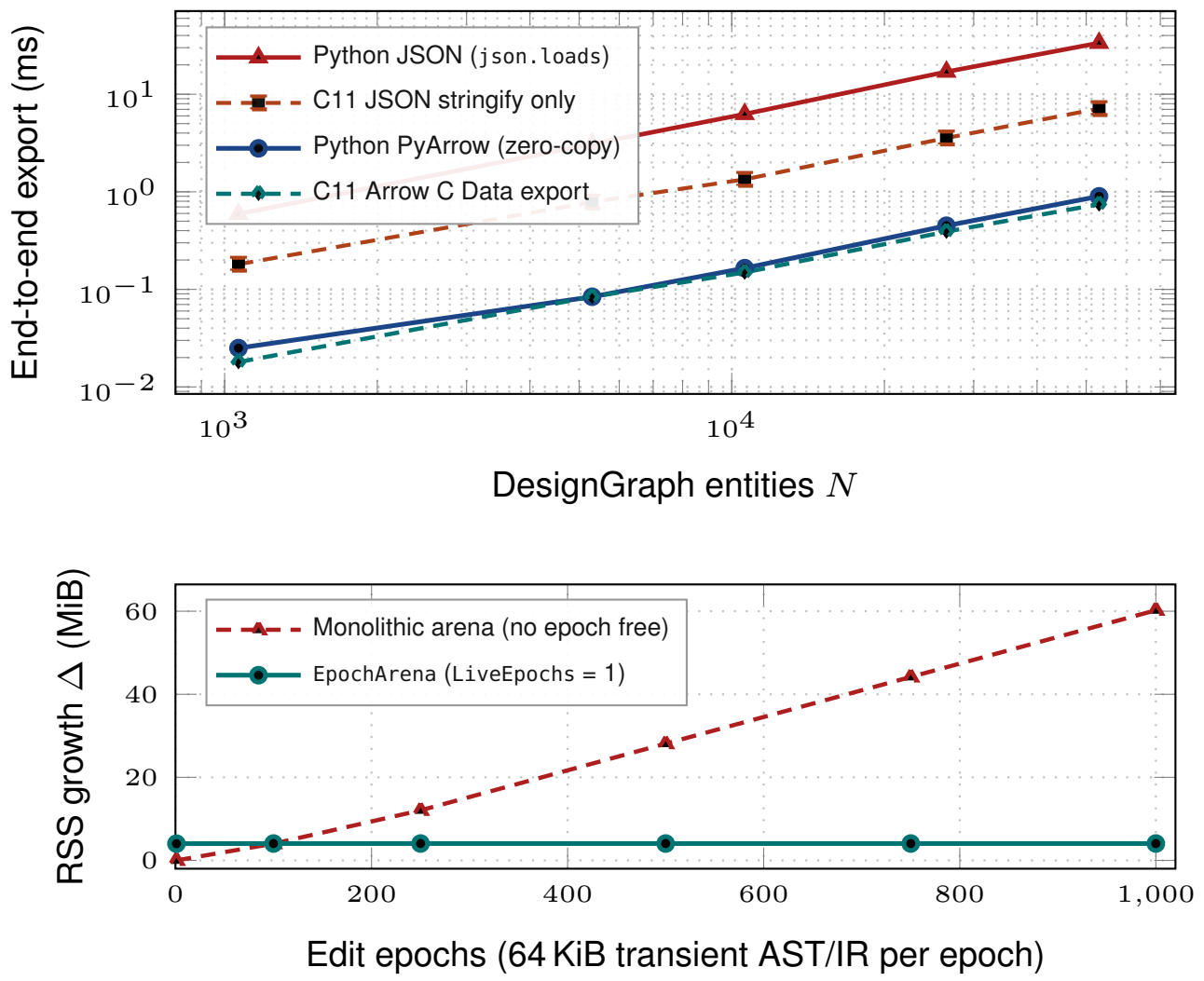
\begin{figure}[t]
\centering
\begin{tikzpicture}
\begin{loglogaxis}[
  name=topplot,
  width=0.98\columnwidth,
  height=4.3cm,
  xlabel={DesignGraph entities $N$},
  ylabel={End-to-end export (ms)},
  xmin=800, xmax=75000,
  grid=both,
  grid style={dotted, black!25},
  label style={font=\sffamily\scriptsize},
  tick label style={font=\sffamily\tiny},
  legend style={
    at={(0.03,0.96)},
    anchor=north west,
    font=\sffamily\tiny,
    fill=white,
    fill opacity=0.92,
    draw=black!40,
    inner sep=1.5pt,
    cells={anchor=west}
  }
]
  \addplot[draw=hazred, solid, line width=0.9pt, mark=triangle*, mark size=1.5pt]
    table[x=entities, y=py_json_ms] {generated/arrow_scaling.dat};
  \addlegendentry{Python JSON (\code{json.loads})}

  \addplot[draw=timrust, densely dashed, line width=0.8pt, mark=square*, mark size=1.3pt]
    table[x=entities, y=c_json_ms] {generated/arrow_scaling.dat};
  \addlegendentry{C11 JSON stringify only}

  \addplot[draw=aonblue, solid, line width=0.95pt, mark=*, mark size=1.4pt]
    table[x=entities, y=py_arrow_ms] {generated/arrow_scaling.dat};
  \addlegendentry{Python PyArrow (zero-copy)}

  \addplot[draw=upfteal, densely dashed, line width=0.85pt, mark=diamond*, mark size=1.5pt]
    table[x=entities, y=c_arrow_ms] {generated/arrow_scaling.dat};
  \addlegendentry{C11 Arrow C Data export}
\end{loglogaxis}

\begin{axis}[
  at={(topplot.below south west)},
  anchor=north west,
  yshift=-4.5mm,
  width=0.98\columnwidth,
  height=3.6cm,
  xlabel={Edit epochs (64\,KiB transient AST/IR per epoch)},
  ylabel={RSS growth $\Delta$ (MiB)},
  xmin=0, xmax=1020,
  ymin=-2,
  grid=both,
  grid style={dotted, black!25},
  label style={font=\sffamily\scriptsize},
  tick label style={font=\sffamily\tiny},
  legend style={
    at={(0.03,0.95)},
    anchor=north west,
    font=\sffamily\tiny,
    fill=white,
    fill opacity=0.92,
    draw=black!40,
    inner sep=1.5pt,
    cells={anchor=west}
  }
]
  \addplot[draw=hazred, densely dashed, line width=0.85pt, mark=triangle*, mark size=1.4pt]
    table[x=epoch, y=mono_mb] {generated/epoch_rss.dat};
  \addlegendentry{Monolithic arena (no epoch free)}

  \addplot[draw=upfteal, solid, line width=0.95pt, mark=*, mark size=1.4pt]
    table[x=epoch, y=epoch_mb] {generated/epoch_rss.dat};
  \addlegendentry{\code{EpochArena} (\code{LiveEpochs} = 1)}
\end{axis}
\end{tikzpicture}
\caption{Measured runtime proofs on \ARCHINFO{}. Top: end-to-end bulk entity export over \code{libsvlang\_sdk\_c} from 1K to \ARROWMAXENT{} entities; zero-copy Arrow + PyArrow finishes \ARROWMAXENT{} entities in \ARROWMAXMS{} versus \JSONMAXMS{} for JSON (\ARROWSPEEDUP{} faster). Bottom: resident memory growth across \EPOCHITERS{} edit epochs; rotating \code{EpochArena} stays at \EPOCHRSSMB{} whereas a monolithic arena grows linearly to \MONORSSMB{}.}
\label{fig:eval_scaling}
\end{figure}

To verify long-lived daemon memory behavior, we commit \EPOCHITERS{} sequential edits, each allocating and touching 64\,KiB of transient AST/IR data inside the snapshot's \code{EpochArena}, and sample Mach \code{task\_info} resident size at epochs 1, 100, 250, 500, 750, and 1,000. As shown in Fig.~\ref{fig:eval_scaling} (bottom), rotating \code{EpochArena} warms to 4.03\,MiB on epoch~1 and remains completely flat at \EPOCHRSSMB{} (4.08\,MiB) from epoch~100 through epoch~1,000 with \code{EpochArena::LiveEpochs()} = \EPOCHLIVEEND{}, whereas an equivalent monolithic bump arena without epoch rotation grows linearly to \MONORSSMB{}.

\subsection{RQ3: Dual-Plane Export Scaling (Arrow vs. JSON)}
We generate hierarchical SystemVerilog SoCs instantiating a 50-signal tile 20, 100, 200, 500, and 1,000 times (yielding 1,065 to \ARROWMAXENT{} \code{DesignGraph} entities) and take the median of 5 runs for both C11-only export and end-to-end Python ingestion (\code{pa.array(g.entities\_arrow())} versus \code{g.export\_entities()} with \code{json.loads}).

\begin{table}[t]
\centering
\caption{Arrow C Data Interface vs. JSON Export Scaling (Median of 5 Runs)}
\label{tab:arrow_scale}
\scriptsize
\setlength{\tabcolsep}{3.5pt}
\begin{tabular}{@{}r r r r r r r@{}}
\toprule
Entities & C Arrow & C JSON & Py+Arrow & Py+JSON & JSON Size & End-to-End \\
$N$ & (ms) & (ms) & (ms) & (ms) & (MiB) & Speedup \\
\midrule
1,065 & 0.018 & 0.181 & 0.025 & 0.593 & 0.12 & 23.7$\times$ \\
5,305 & 0.084 & 0.785 & 0.084 & 3.089 & 0.60 & 36.8$\times$ \\
10,605 & 0.149 & 1.341 & 0.165 & 6.257 & 1.21 & 37.9$\times$ \\
26,505 & 0.391 & 3.561 & 0.449 & 16.990 & 3.07 & 37.8$\times$ \\
\ARROWMAXENT{} & 0.745 & 7.128 & 0.899 & 33.544 & 6.16 & \ARROWSPEEDUP{} \\
\bottomrule
\end{tabular}
\end{table}

Table~\ref{tab:arrow_scale} and Fig.~\ref{fig:eval_scaling} (top) confirm linear scaling with a wide constant-factor gap. At \ARROWMAXENT{} entities, JSON stringifies \JSONMAXMB{} of text in \CJSONMAXMS{} and takes \JSONMAXMS{} end-to-end in Python. Zero-copy Arrow C Data export takes \CARROWMAXMS{} in C11 (\CARROWSPEEDUP{} faster) and \ARROWMAXMS{} end-to-end in Python + PyArrow (\ARROWSPEEDUP{} faster).

\subsection{RQ4: Engineering Reuse and Small-Tool Footprint}
Across the codebase, \code{svlang-sdk} concentrates five frontends, incremental queries, layered overlays, word-level RTL IR, \code{.svdb}, four language bindings, and four protocol servers into \SDKSRCLOC{} non-test LOC (\SDKCORELOC{} core, \SDKFELOC{} frontends, \SDKIRLOC{} IR/views, \SDKABILOC{} C11 ABI, \SDKBINDLOC{} bindings, \SDKTOOLSLOC{} tools/CLI). On large engines, linking \code{svlang-sdk} eliminated \SVPPDELLOC{} lines of duplicated frontend code in \code{sv++} and isolates \INFDUPTOTAL{} lines of removable duplication in \code{InFormal}. On small tools, all four executable proofs stay compact: \CSMOKELOC{} LOC (C11 smoke), \CPLUGINLOC{} LOC (C11 custom pass plugin), \PYAUDITLOC{} LOC (Python/PyArrow UPF crossing auditor), and \DRIFTAUDITLOC{} LOC (C++23 SDC+RDL drift auditor).

\sectionproof{VII -- Script-Generated Numbers \& Raw Logs}{%
Every table entry, inline macro, and plot point in Fig.~\ref{fig:eval_scaling} is emitted automatically by \code{bench/run\_all\_proofs.py} into \code{generated/numbers.tex}, \code{generated/arrow\_scaling.dat}, and \code{generated/epoch\_rss.dat}, with raw stdout archived in \code{reviews/bench-2026-12-01.txt}.}

\section{Related Work, Limitations, and Conclusion}
\label{sec:related}

\subsection{Related Work}
\textbf{Hardware Compiler Infrastructures.} MLIR~\cite{lattner2021mlir} and CIRCT~\cite{eldridge2021circt} bring LLVM-style multi-level lowering (\code{hw}, \code{comb}, \code{seq}, \code{sv}) to hardware synthesis and verification, and LLHD~\cite{schuiki2020llhd} defines a rigorous multi-level simulation IR. \code{svlang-sdk} targets a different point in the design space: a zero-dependency frontend and analysis spine built for long-lived IDE/MCP daemons, multi-domain overlays, and frozen C11/Arrow FFI, keeping CIRCT/MLIR as an optional downstream backend rather than an internal context dependency. OpenROAD's OpenDB~\cite{ajayi2019openroad} proved direct-on-database efficiency for physical backend flows; \code{svlang-sdk} applies that discipline to multi-domain VLSI frontends.

\textbf{SystemVerilog Frontends and Data Models.} Slang~\cite{popoloski2024slang}, Verible~\cite{verible2024}, Verilator~\cite{snyder2020verilator}, Yosys~\cite{wolf2013yosys}, and Surelog/UHDM~\cite{dargelas2020surelog} advance open-source SystemVerilog parsing, linting, simulation, and synthesis. Each focuses primarily on SystemVerilog RTL or synthesis; \code{svlang-sdk} unifies SystemVerilog with UPF~3.1, SystemC~3.0, SDC, and SystemRDL/IP-XACT under one dense \code{EntityId} graph and frozen C11/Arrow ABI.

\textbf{Incremental Compilers, Scene Graphs, and Data Planes.} Roslyn's red-green trees~\cite{roslyn_redgreen} and Salsa's durability/early-cutoff query model~\cite{salsa_rs} established demand-driven IDE compilation for software languages; OpenUSD~\cite{pixar_openusd} established non-destructive layered opinions for massive 3D hierarchies; the Apache Arrow C Data Interface~\cite{apache_arrow_c_abi} eliminated cross-language columnar serialization overhead. \code{svlang-sdk} adapts and combines these three mechanisms specifically for hardware elaboration, multi-domain intent provenance, and bounded AI agent protocols~\cite{mcp_spec_2026}.

\subsection{Threats to Validity and Current Boundaries}
We record four honest boundaries of the current release (\code{\SVLANGCOMMIT{}}):
\begin{enumerate}
  \item \textbf{\code{InFormal} migration is staged, not finished.} \code{InFormal} (\code{\INFCOMMIT{}}) currently consumes our Rust \code{svlang} crates and \code{.svkdb} bundles; retiring its \INFDUPTOTAL{} LOC of parallel UPF, structural-graph, and MCP crates onto the safe Rust \code{svlang-sdk} C11 bindings is engineering work in progress, not yet merged.
  \item \textbf{Frontend subset scope.} The SDC and SystemRDL/IP-XACT frontends cover core clocks, I/O delays, timing exceptions, address maps, registers, and bitfields, but do not yet evaluate arbitrary Tcl loops in legacy SDC scripts or full SystemRDL dynamic property expressions.
  \item \textbf{Synthetic scaling corpus.} RQ3 scales a realistic hierarchical 50-signal tile up to \ARROWMAXENT{} entities to isolate ABI export cost cleanly; full multi-million-gate industrial SoC elaboration benchmarks (and cross-process shared workspace daemon latency) are left to the follow-on journal study.
  \item \textbf{Untrusted plugin sandboxing.} Native C11 plugins run in-process via \code{svsdk\_plugin\_descriptor\_v1}; WebAssembly Component Model (WIT) isolation for untrusted third-party extensions remains future work.
\end{enumerate}

\subsection{Conclusion}
Building VLSI frontend tools should not require maintaining a separate parser, elaborator, power-intent database, and JSON serializer for every checker. \code{svlang-sdk} shows that a compact, zero-dependency C++23 spine combining Salsa-style incremental queries, epoch-scoped arenas, OpenUSD-style non-destructive overlays, macro-aware transactional refactoring, and a frozen C11/Arrow dual-plane ABI serves both 70K--160K-line verification engines and sub-150-line polyglot frontend tools without memory leaks, C++ ABI lock-in, or serialization stalls.

\sectionproof{VIII -- Pre-Submission Audit \& Reproducibility}{%
This manuscript passes \code{paper-sheen-lint --all-tools --strict}, \code{paper-bib-audit --strict}, \code{paper-claim-extract}, clean \code{pdflatex}/\code{bibtex} compilation with zero undefined references, and visual inspection of every rendered page and figure.}

\IEEEtriggeratref{18}
\bibliographystyle{IEEEtran}
\bibliography{refs}

\end{document}